\documentclass[fleqn, usenatbib]{mnras}

\usepackage[T1]{fontenc}

\DeclareRobustCommand{\VAN}[3]{#2}
\let\VANthebibliography\thebibliography
\def\thebibliography{\DeclareRobustCommand{\VAN}[3]{##3}\VANthebibliography}

\usepackage{graphicx}        % Include figure files
\usepackage{amsmath}         % Advanced maths commands
\usepackage{amssymb}         % Extra maths symbols
\usepackage{bm}              % Bold math symbols
\usepackage{booktabs}        % Tables horizontal lines
\usepackage{scalerel}        % Scale subscript
\usepackage{xcolor}          % Color
\usepackage{upquote}         % lstlisting quotes
\usepackage{subcaption}      % Subfigure
\usepackage{multirow}        % Tables join rows
\usepackage{pdflscape}       % Landscape table
\usepackage{microtype}       % Small typographic adjustments
\usepackage{pgffor}          % Foreach loop
\usepackage{crossreftools}   % Labels in enumerations with references
\usepackage{orcidlink}       % OrcID icon and link

\usepackage{enumitem}        % Customize enumerations
\setlist[enumerate]{style=standard,
                    align=left,
                    labelindent=1em,
                    labelwidth=!,
                    leftmargin=*,
                    itemindent=0em}

\definecolor{key1}{RGB}{122, 5, 137}
\definecolor{key2}{RGB}{34, 19, 163}

\usepackage{listings} % Insert code
\newcommand*{\dpi}{600} %Resolution images: dpi = 300 or 600

\newcommand*{\orcid}[1]{\;\!\orcidlink{#1}\;\!}

\newcommand*{\units}[1]{\scalebox{0.8}{(#1)}}

\newcommand*{\Sun}{\protect\scalebox{0.7}{$\odot$}}
\newcommand*{\Helio}{{\rm h}}
\newcommand*{\Heliosmall}{\protect\scalebox{0.5}{${\rm h}$}}
\newcommand*{\SunU}{\protect\scalebox{0.5}{U}}
\newcommand*{\SunV}{\protect\scalebox{0.5}{V}}
\newcommand*{\SunW}{\protect\scalebox{0.5}{W}}

\newcommand*{\RangeNI}[2]{(#1\,\text{,}\,#2)}
\newcommand*{\RangeINI}[2]{[\:\!#1\,\text{,}\,#2)}
\newcommand*{\pd}[1]{\!\!\;\times\!10^{#1}}

\newcommand*{\var}[1]{\mbox{\footnotesize$(#1)$}}
\newcommand*{\vvar}[1]{\mbox{\footnotesize$\big(#1\big)$}}

\newcommand*{\svar}[1]{\!\mbox{\footnotesize$(#1)$}}

\newcommand*{\BP}{{G_{\rm BP}}}
\newcommand*{\RP}{{G_{\rm RP}}}

\newcommand*{\gz}{{g\;\!\textnormal{-}\;\!z}}

\newcommand*{\MH}{{\rm [M\!\!\;/\!\!\;H]}}

\newcommand*{\nbody}{\hbox{\textit{N}\!\!\:-body}}
\newcommand*{\STube}{\hbox{S\hspace{0.075em}-\hspace{-0.025em}Tube}}

\makeatletter
\newcommand*{\smallrel}[2][0.8]{%
  \mathrel{\mathpalette{\smallrel@{#1}}{#2}}%
}

\newcommand*{\smallrel@}[3]{%
  \sbox0{$#2\vcenter{}$}%
  \dimen@=\ht0 %
  \raise\dimen@\hbox{%
    \scalebox{#1}{%
      \raise-\dimen@\hbox{$#2#3\m@th$}%
    }%
  }%
}

\newcommand*{\GtrSim}{\smallrel\gtrsim}
\newcommand*{\LessSim}{\smallrel\lesssim}

\newcommand*{\Approx}{\smallrel\sim}

\makeatletter
\newcommand*{\smallrelin}[2][0.9]{%
  \mathrel{\mathpalette{\smallrel@{#1}}{#2}}%
}

\newcommand*{\In}{\smallrelin\in}

\DeclareMathOperator{\mean}{mean}

\DeclareMathOperator{\variance}{var}

\definecolor{mycolour}{HTML}{D62728}

\newcommand{\s}[1]{
  \foreach \n in {1,...,#1}{\!}
}

\makeatletter
\newcommand{\optionaldesc}[2]{%
  \phantomsection
  #1\protected@edef\@currentlabel{#1}\label{#2}%
}
\makeatother

\title[The cause of the GD-1 density variations]{A view of GD-1 in angle-action coordinates: The density gaps are caused by a rapid mass loss of a dissolved cluster}

\author[C. G. Palau et al.]{Carles~G.~Palau\orcid{0000-0002-7583-534X}$^{1,2}$\thanks{E-mail: cgpalau@sjtu.edu.cn},
Wenting~Wang\orcid{0000-0002-5762-7571}$^{1,2}$\thanks{E-mail: wenting.wang@sjtu.edu.cn},
Binbin~Gao$^{1,2}$,
Jiaxin~Han\orcid{0000-0002-8010-6715}$^{1,2}$\thanks{E-mail: jiaxin.han@sjtu.edu.cn}
\\
$^{1}$Department of Astronomy, Shanghai Jiao Tong University, 800 Dongchuan Road, Shanghai 200240, China\\
$^{2}$Shanghai Key Laboratory for Particle Physics and Cosmology, 800 Dongchuan Road, Shanghai 200240, China\\
}

\date{Accepted XXX. Received YYY; in original form ZZZ}

\pubyear{2026}

\begin{document}
\label{firstpage}
\pagerange{\pageref{firstpage}--\pageref{lastpage}}
\maketitle

\begin{abstract}
We study the density distribution of the GD-1 stellar stream using astrometric data from the \textit{Gaia}-DR3 catalogue and photometry from the DESI Legacy Imaging Surveys-DR11. We select a total of $938$ highly likely stream members. This star selection confirms that the stream has four density peaks, separated by three underdensities or gaps, and one extension along the leading arm of the stream. We eliminate the projection distortions by using angle-action coordinates. The corrected data reveals that the four peaks are located at regular intervals along the stream. In addition, the inner peaks resemble each other and are thinner and less populated than the outer peaks. Similarly, the gaps exhibit a high degree of symmetry. We explain this density distribution using an \nbody\ simulation of a stellar cluster with a mass similar to that of a globular cluster, but with a significantly wider density distribution. This cluster was accreted $1.65$~Myr ago, and lost its mass rapidly due to three tidal shocks, eventually fully dissolving. The stripped stars move along the stream with different velocity distributions, and accumulate at certain locations, forming the characteristic density variations of GD-1. This model can reproduce the four peaks and three gaps of the stream, but produces a stream wider than observed. It also overestimates the number of observed stars, implying the presence of dark matter within the cluster. Additionally, the model overestimates the number of stars in the central gap, suggesting the existence of an unseen mass concentration in the centre of the progenitor cluster.
\end{abstract}


%Cite alias: \citetalias, \citepalias

% Cite alias definitions:
\defcitealias{2008gady.book.....B}{BT}
%\defcitealias{2019MNRAS.488.1535P}{PM19} %M68
%\defcitealias{2021MNRAS.504.2727P}{PM21} %NGC 3201
%\defcitealias{2023MNRAS.524.2124P}{PM23} %Potential MW
%\defcitealias{2025MNRAS.539.2718P}{P25}  %Invi
%\defcitealias{2026MNRAS.545f1974P}{P26a} %Internal structure
%\defcitealias{2026MNRAS.553g1971P}{P26b} %Improved constraints
%%%%%%%%%%%%%%%%%%%%%%%%%%%%%%%%%%%%%%%%%%%%%%%%%%

%%%%%%%%%%%%%%%%% BODY OF PAPER %%%%%%%%%%%%%%%%%%

\section{Introduction}\label{introduction}

The stellar stream GD-1 was discovered by \citet{2006ApJ...643L..17G} using photometric data from the SDSS survey \citep{2000AJ....120.1579Y}. The stream was revealed to be a long, thin structure, flowing along a smooth path of about 60 deg in the northern Galactic hemisphere. Additionally, density fluctuations of unclear nature were observed along its path. It was also immediately established that the stream had no obvious associated progenitor, and was composed of old, metal-poor stars. Improved photometric observations confirmed these findings and extended the length of the stream up to about 80 deg on the sky \citep{2009ApJ...697..207W, 2010ApJ...712..260K, 2013ApJ...768..171C, 2017RAA....17...62L, 2018MNRAS.477.1893D}.

The advent of the \textit{Gaia} mission \citep{2016A&A...595A...1G} marked a turning point because it made it possible to study the stream by selecting its individual stellar components instead of using integrated photometry of certain areas of the sky. The first star selections were made using astrometric data from the \textit{Gaia}-DR2 catalogue \citep{2018A&A...616A...1G} in combination with photometry from Pan-STARRS \citep{2016arXiv161205560C} and other spectroscopic surveys, and included approximately a thousand stream members \citep{2018ApJ...863L..20P, 2020ApJ...891..161I, 2020MNRAS.494.5315D}. In addition, these works revealed the presence of a variety of structures that appear projected in close proximity to the GD-1 stream, such as moving groups (spur and blob), envelope stars \citep[cocoon;][]{2019ApJ...881..106M} and a stellar stream \citep[Kshir;][]{2019ApJ...886L...7M}. These stream star selections have been improved using the \textit{Gaia}-DR3 catalogue \citep{2023A&A...674A...1G}. In general, they include more stars with better signal-to-noise ratios \citep{2023MNRAS.521.2087V, 2024ApJ...967...89I, 2025MNRAS.536.1104S, 2025ApJ...980..253S, 2025ApJ...988...45T}.

In parallel, the GD-1 stellar stream has been the object of several spectroscopic studies. These have confirmed that the stream is metal-poor \citep{2019ApJ...877...13H, 2018ApJ...869..122L} and estimated that the abundance of several elements is consistent with a low-mass progenitor \citep{2022MNRAS.515.5802B, 2025ApJ...989L..52Z, 2026ApJ..1000...40L}. They have also determined that the stream and the off-track structures are spectroscopically consistent with having a common origin \citep{2020ApJ...892L..37B, 2021ApJ...911L..32G}. In addition, large spectroscopic surveys such as DESI \citep{2023ApJ...947...37C} are providing line-of-sight velocity measurements for large areas of the sky, including the GD-1 stream. These measurements are being used to remove foreground star contamination and to determine the internal velocity dispersion of the stream with high precision \citep{2025ApJ...980...71V, 2026arXiv260420958J}.

One of the characteristics of GD-1 that has attracted more attention is the presence of density variations along its track. Early observations with SDSS showed several density fluctuations that exceeded those expected from observational noise, but their exact number and size were unclear. In contrast, the \textit{Gaia} data revealed three prominent gaps, or equivalently, four density peaks. Furthermore, these gaps were found to be spaced at fairly regular intervals\footnote{The density along the stream is shown, for example, in Figure~6 of \citet{2020ApJ...891..161I} or Figure~5 of \citet{2025ApJ...988...45T}.}. While many streams present gaps or other irregularities, especially broad ones like the Sagittarius stream, there is no other known stream with such a thin structure and a large number of regular density variations as those presented by GD-1 \citep[e.g.][]{2025NewAR.10001713B}.

Several possibilities have been explored to explain the formation of gaps in stellar streams due to perturbations caused by baryonic structures. In general, an accretion event involving a stream progenitor and its parent dwarf galaxy can result in a stream with strong density variations, as shown by \citet{2021MNRAS.501..179M}. In the case of GD-1, collisions with giant molecular clouds \citep{2016MNRAS.463L..17A}, globular clusters \citep{2022ApJ...941..129D}, or dwarf galaxies such as Sagittarius \citep{2022MNRAS.516.1685D} can cause stars to deviate from the stream track. However, such interactions are highly improbable, and even when they do occur, they cannot produce gaps that are exactly the same in number, shape and position as those observed in GD-1.

Similarly, the gaps can be caused by collisions with clumps of dark matter or subhalos. These are generally predicted by $\Lambda$CDM and alternative dark matter cosmological models \citep[e.g.][]{2026arXiv260728564N}. Extensive research has been conducted to study the impact of subhalos on stellar streams \citep[e.g.][]{2002ApJ...570..656J, 2002MNRAS.332..915I, 2015MNRAS.450.1136E, 2015MNRAS.454.3542E, 2016MNRAS.457.3817S}. In the case of GD-1, encounters with massive subhalos can produce large gaps \citep{2016ApJ...820...45C, 2019ApJ...880...38B, 2021MNRAS.502.2364B, 2025ApJ...978L..23Z}, while encounters with small subhalos can produce heating or increase in the velocity dispersion of the stream \citep{2025ApJ...989...38C, 2026ApJ..1004...62N}. Unlike known baryonic structures, this possibility offers greater flexibility in terms of the quantity, distribution, and properties of the perturbers. Nevertheless, regardless of the cosmological scenario, the likelihood of three large subhalos impacting the stream at approximately regular intervals is very low.

There are other dynamical effects than can explain the presence of density variations in stellar streams. For example, the stream stars can accumulate at regular intervals due to epicyclic motions \citep[e.g.][]{2008MNRAS.387.1248K, 2009MNRAS.392..969J}. In addition, streams located close to strong resonances in phase-space can develop gaps and other complex structures \cite{2023ApJ...954..215Y}. In the case of GD-1, neither of these possibilities can reproduce the size, number and regularity of its density variations. Alternatively, \citet{2019MNRAS.485.5929W} studied the possibility that a dissolved cluster can appear as a gap after dissolution, as the stars move away from the progenitor's remnant. This mechanism alone can only explain one gap. However, when combined with a rapid mass loss from the progenitor cluster along its orbit, it constitutes the basis of our modelling efforts.

In this paper, we demonstrate that the density variations in GD-1 follow a symmetric pattern, form by three gaps and four peaks spaced at regular intervals. The central peaks are similar to each other and are thinner than the outer peaks. This structure cannot be explained by any of the previously studied mechanisms. We therefore propose a new explanation: The density variations of GD-1 are the result of a rapid mass loss of a recently dissolved cluster. In this scenario, an accreted progenitor cluster experiences two tidal shocks at pericentres, losing the majority of its mass in the process. The cluster then fully dissolves in the third tidal shock before the present time. This generates waves of stripped stars that expand and move along the stream at different velocities. These stars accumulate at certain locations and form the characteristic peaks and density gaps observed in the GD-1 stellar stream.

The exposition is structured as follows: In Section~\ref{selection}, we introduce our stream star selection, and in Section~\ref{aa_coord}, we describe the structure of the stream using the angle-action formalism. In Section~\ref{dyn_cluster}, we outline the dynamics of a cluster in dissolution using an \nbody\ simulation, and in Section~\ref{mock_obs}, we introduce the methodology to generate mock observations from this simulation. In Section~\ref{opti_obs}, we determine the best-fitting model to the surface density of the GD-1 stream and compare it with the real data. Finally, we present our conclusion in Section~\ref{conclusion}.

\section{The GD-1 stream star selection}\label{selection}

In this section, we select the stars belonging to the GD-1 stellar stream. Our focus is on the thin component of the stream because we aim to study the density variations along its track. We therefore design a set of selection filters to exclude any parallel structures and minimise the quantity of expected star foreground. Our methodology combines the astrometric properties of the stars in the \textit{Gaia} Data Release 3 catalogue \citep[GDR3,][]{2023A&A...674A...1G} with photometric data from the DESI Legacy Imaging Surveys \citep[LS,][]{2019AJ....157..168D}. We use the photometric measurements from the LS Data Release 11 (LS-DR11) because they are more precise than those from the \textit{Gaia} catalogue. This survey covers the entire sky, excluding the stars within a Galactic latitude of $b\pm10$~deg, which roughly corresponds to the disc and the Galactic centre. We have cross-matched both catalogues using the \textit{Gaia} \texttt{source\_id} of each star, which is included in LS-DR11 under the name \texttt{REF\_ID}. Within the GD-1 footprint, LS-DR11 provides photometric measurements for all GDR3 stars, except for a small number of poorly resolved sources.

\begin{figure*}
    \centering
    \includegraphics[width=1.0\textwidth]{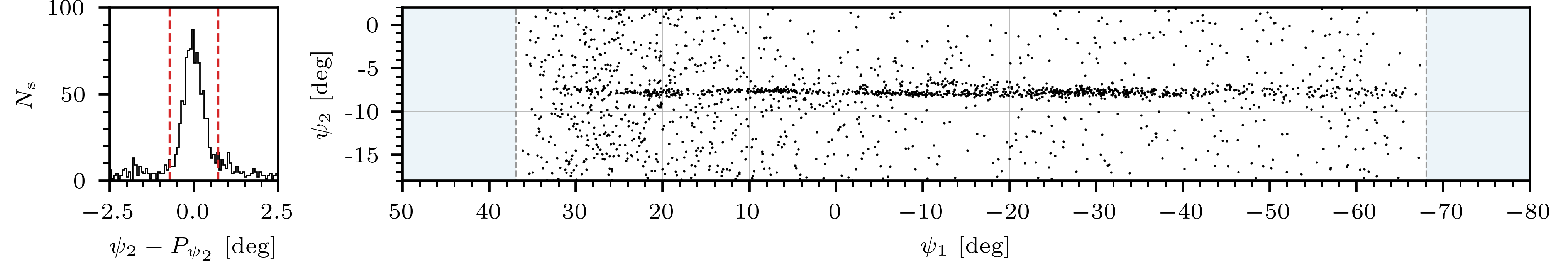}
    \caption{Stars passing through filters (1-16) excluding the filter in $\psi_2$ space (7). \textit{Left:} Number of stars $N_{\rm s}$ in $6.25\pd{-2}$~deg bins of the difference between the rotated sky coordinate $\psi_2$ and the GD-1 stream track $P_{\psi_2}$. The selection boundaries defined in filter (7) are shown as vertical red dashed lines. \textit{Right:} Rotated sky coordinates $\psi_1$ and $\psi_2$. The sky area restricted by the filters in $\mu_{\psi_{1\ast}}$ (9-11) is shaded in blue, and their boundaries are highlighted with grey dashed lines. The GD-1 stream is visible as a rectilinear star overdensity formed by four peaks separated by three gaps, and a extension for $\psi_1 \LessSim -45$~deg. The leading arm corresponds to $\psi_1<0$~deg. The spur is visible above the stream at about $\psi_1 \Approx -12.5$~deg.}
    \label{sky_coordinates}
\end{figure*}

\subsection{Definition of the GDR3 filter}\label{gaia_filter}

In order to eliminate low-quality measurements, we first apply the following quality filters to the GDR3 catalogue\footnote{\url{https://gea.esac.esa.int/archive/documentation/GDR3/Gaia_archive/chap_datamodel/sec_dm_main_source_catalogue/ssec_dm_gaia_source.html}}:
\begin{enumerate}
    \setlength\itemsep{0.5em}
    \item[(1)] \texttt{ruwe} $<1.2$
    \item[(2)] \texttt{visibility\_periods\_used} $\geqslant10$
    \item[(3)] \texttt{duplicate\_source} = False
    \item[(4)] \texttt{astrometric\_params\_solved} $\geqslant31$.
\end{enumerate}
We also eliminate foreground stars with large parallaxes, as well as the faintest stars, due to significant observational uncertainty in their proper motions. Thus, we restrict our selection to:
\begin{enumerate}
    \setlength\itemsep{0.5em}
    \item[(5)] \texttt{parallax} $< 1.5$ mas
    \item[(6)] \texttt{phot\_g\_mean\_mag} $<19.75$ mag.
\end{enumerate}

\begin{figure}
    \centering
    \includegraphics[width=1.0\columnwidth]{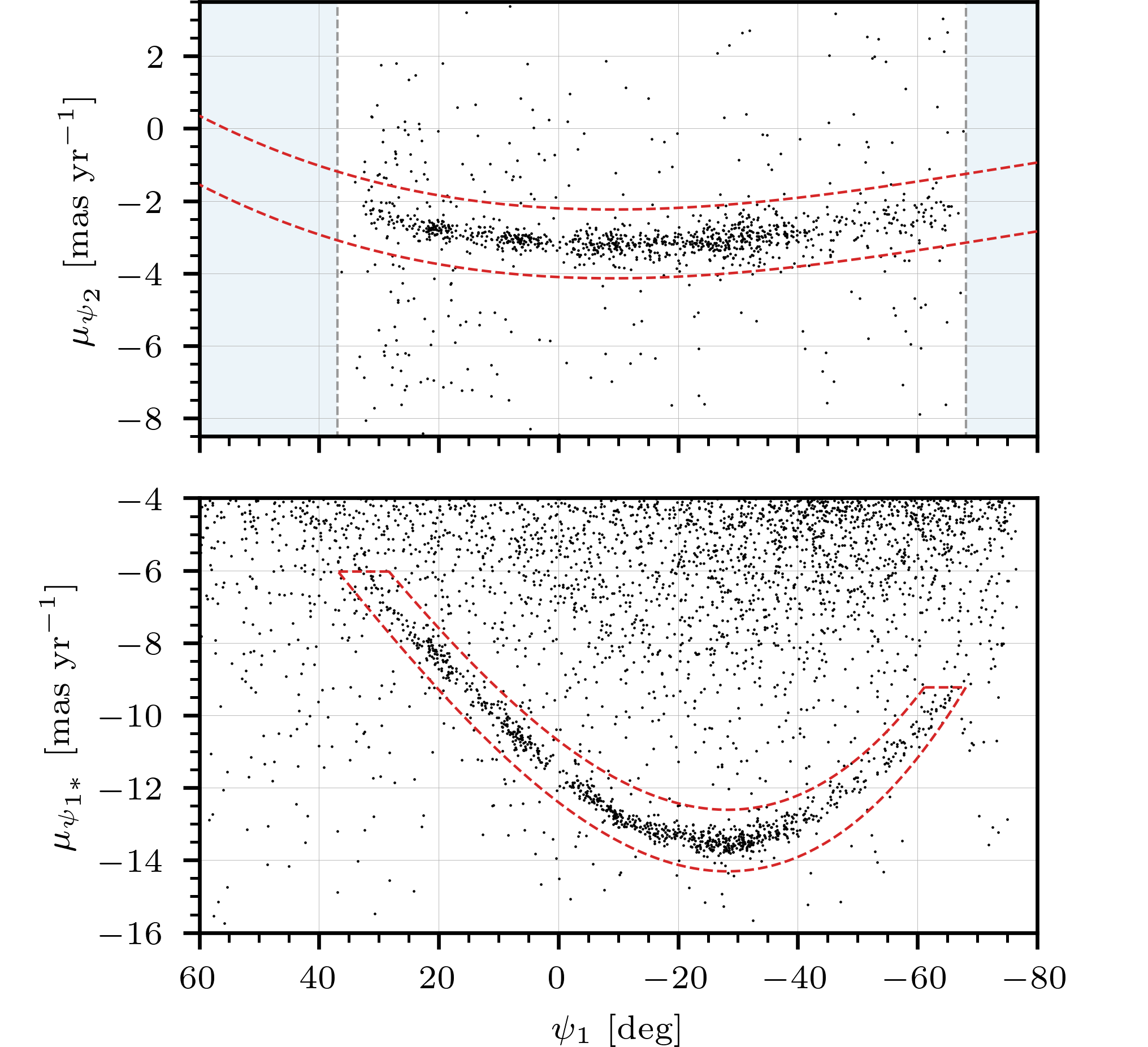}
    \caption{\textit{Top:} Proper motion $\mu_{\psi_2}$ against the rotated sky coordinate $\psi_1$ of the stars passing through the filters (1-16) excluding the filter in $\mu_{\psi_2}$ space. The red dashed lines indicate the limits of the selection filter (8). The shaded areas with a grey dashed boundaries indicate the zones with no stars because they are cut by the filters in $\mu_{\psi_{1\ast}}$ (9-11). \textit{Bottom:} Proper motion $\mu_{\psi_{1\ast}}$ against $\psi_1$ of the stars passing the filter (1-16) excluding the filters in $\mu_{\psi_{1\ast}}$ space. The red dashed lines indicate the limits of the selection filters (9-11).}
    \label{proper_motions}
\end{figure}

In order to define the stream track, we rotate the sky coordinates to minimise the curvature of the stream and to locate the origin at the position of its central gap (Section~\ref{final_selection}). The rotation matrix from the ICRS sky coordinates $\{\delta, \alpha\}$ to the sky coordinates aligned with the stream $\{\psi_1, \psi_2\}$\footnote{The rotated sky coordinates are usually named $\{\phi_1, \phi_2\}$ in the literature. However, we do not follow this convention in order to avoid confusion with the rotation introduced by \citet{2010ApJ...712..260K}.} is given in Appendix~\ref{App1:sky}. The stream track is obtained by fitting a polynomial to the final star selection in each phase-space coordinate as a function of $\psi_1$. The coefficients of the polynomials are computed using an iterative process, since the final star selection depends on them. Their numerical values are listed in Appendix~\ref{App2}. These polynomials are named $P_k\var{\psi_1}$, where $k\equiv\{r_{\Helio}, \psi_2, v_{r_{\Heliosmall}}, \mu_{\psi_{2}}, \mu_{\psi_{1\ast}}\}$ and $\psi_1 \In \RangeNI{-90}{60}$~deg. Using these polynomials, we select the stars that fulfil the following conditions:
\begin{enumerate}
    \setlength\itemsep{0.75em}
    \item[(7)] $\big|\psi_2 - P_{\psi_2}\var{\psi_1}\big| < 0.725$ deg
    \item[(8)] $\Big|\mu_{\psi_2} - P_{\mu_{\psi_2}}\var{\psi_1}\Big| < 0.95$ mas yr$^{-1}$
    \item[(9)] $\Big|\mu_{\psi_{1\ast}} - P_{\mu_{\psi_{1\ast}}}\var{\psi_1}\Big| < 0.85$ mas yr$^{-1}$
    \item[(10)] $\mu_{\psi_{1\ast}} < -9.2$ mas yr$^{-1}$ \quad for \quad $\psi_1 \leqslant 0$ deg
    \item[(11)] $\mu_{\psi_{1\ast}} < -6$ mas yr$^{-1}\phantom{.2}$ \quad for \quad $\psi_1 > 0$ deg.
\end{enumerate}
The condition (7) selects the stars within a narrow range in $\psi_2$. This is illustrated in the left panel of Figure~\ref{sky_coordinates}, where the vertical red dashed lines indicate the limits of the filter. The conditions (8) and (9) select stars following the stream track in proper motions, and (10) and (11) are included to remove foreground stars at the extreme of the leading ($\psi_1 < 0$ deg) and trailing ($\psi_1 > 0$ deg) arms in $\mu_{\psi_1}$ space. Similarly, the red dashed lines in Figure~\ref{proper_motions} show the limits of the selection filters in proper motion space. In both plots, we can see how the stream is clearly visible among a small amount of star contamination.

%Figure: sky_coordinates

\subsection{Definition of the LS-DR11 filter}\label{ls_filter}

The LS-DR11 catalogue includes several statistics that quantify the quality of the data for each band\footnote{\url{https://www.legacysurvey.org/dr11/catalogs/}}. Following \citet{2021MNRAS.502.4328R}, we apply the following filters to remove low-quality data:
\begin{enumerate}
    \setlength\itemsep{0.5em}
    \item[(12)] \texttt{NOBS\_i} $> 0$
    \item[(13)] \texttt{FRACMASKED\_i} $< 0.4$
    \item[(14)] \texttt{FRACIN\_i} $> 0.3$
    \item[(15)] \texttt{FRACFLUX\_i} $< 5$,
\end{enumerate}
where $\texttt{i}\equiv\{\texttt{G}, \texttt{R}, \texttt{Z}\}$ refers to the $g$, $r$, and $z$ bands in the DECam photometric system. The fluxes (\texttt{FLUX\_i}) are provided in nanomaggies, alongside the transmission coefficients (\texttt{MW\_TRANSMISSION\_i}) derived from the Galactic extinction maps of \citet{1998ApJ...500..525S}. The conversion from flux to magnitude $m_\texttt{i}$ is computed using the following expression:
\begin{equation}\label{flux_to_m}
    m_\texttt{i} = 22.5 - 2.5\log_{10}\!\var{\texttt{FLUX\_i} / \texttt{MW\_TRANSMISSION\_i}}.
\end{equation}
The absolute magnitudes of the stars are determined on the assumption that they belong to the stream. The distance is therefore obtained by evaluating the GD-1 stream track $P_{r_{\Heliosmall}}\var{\psi_1}$ defined in Appendix~\ref{App2}, where $r_{\Helio}$ is the heliocentric radius. A detailed description of how this distance is estimated from the photometry of the stars is provided in Appendix~\ref{App3}.

The left panel of Figure~\ref{cmd} shows the colour-magnitude diagram of the stars passing through the filters (1-15) as black dots. An isochrone from PARSEC\footnote{\url{https://stev.oapd.inaf.it/cgi-bin/cmd}} \citep{2012MNRAS.427..127B} of metallicity $\MH = -2.1$ and age = $12.5$~Gyr is superimposed as a solid red line. We have corrected the colour index $\gz$ of the isochrone by adding a factor $\delta\var{\gz} \simeq 0.035$~mag to improve the fit to the observed stellar population. The main sequence, turnoff point, and subgiant branch are clearly visible among the star contamination. A significant number of unresolved binaries of approximately equal mass are present, with absolute magnitudes in the $r$-band $M_r$ about $2.5\log_{10}\!\var{2}$ mag above the main sequence. In addition, possible blue stragglers are also visible around $\gz\Approx-0.25$~mag and $M_r\Approx2.8$~mag.

\begin{figure}
    \centering
    \includegraphics[width=1.0\columnwidth]{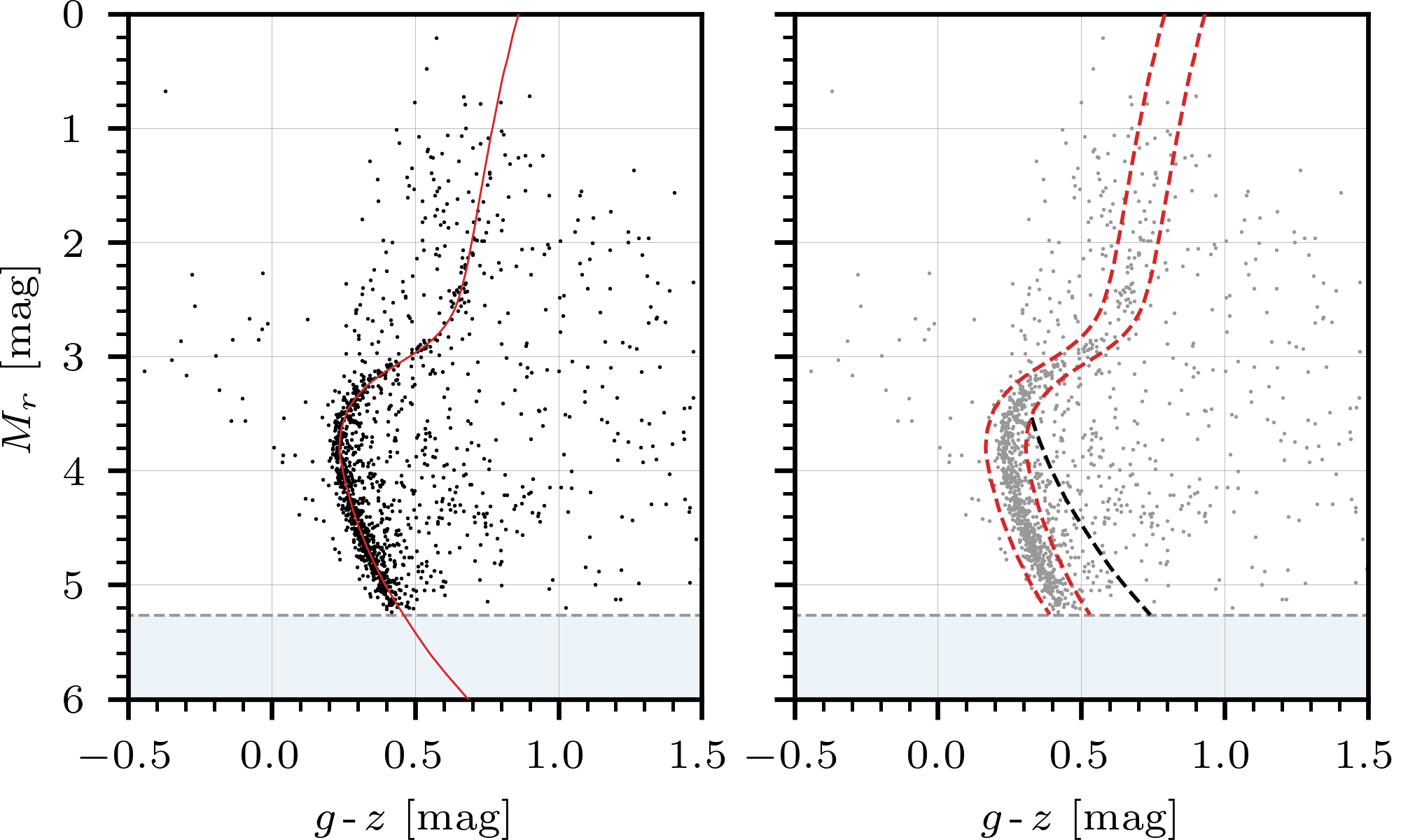}
    \caption{\textit{Left:} Colour-magnitude diagram of the stars that pass through the filters (1-15). The absolute magnitudes in the $r$-band $M_{\rm r}$ are computed by evaluating the GD-1 distance track $P_{r_{\Helio}}$ at the position $\psi_1$ of each star. The filter (6) removes the stars within the shaded area with a grey dashed boundary. The boundary $M_r \simeq 5.27$~mag corresponds to the faintest star in this selection (\textit{Gaia} $g = 19.75$~mag) at the point in GD-1's orbit closest to the Sun ($r \simeq 7.63$~kpc). \textit{Left:} A synthetic stellar population of GD-1 generated by PARSEC is shown in red. Its colour index $g\;\!\textnormal{-}\;\!r$ includes a correction to improve the fit to the observed population. \textit{Right:} The limits of the condition (16.1) are shown as red dashed lines, and the outer limit of the condition (16.2) is shown as a black dashed line. The selected stars are located within these boundaries.}
    \label{cmd}
\end{figure}

Given the isochrone in terms of the colour index $\gz$ as a function of the absolute magnitude in the $r$-band $I_{\gz}\var{M_r}$, and defining the error for the main sequence, the subgiant branch, and red giant branch as:
\begin{equation}
 \epsilon_{\rm ms} \equiv \gz - I_{\gz}\var{M_r},
\end{equation}
and the error for the unresolved binaries as:
\begin{equation}
 \epsilon_{\rm ub} \equiv \gz - I_{\gz}\vvar{M_r + 2.5\log_{10}\!\var{2}},
\end{equation}
we define the following filter to select the GD-1 stream stars:
\begin{enumerate}
    \setlength\itemsep{0.5em}
    \item[(16)] $\begin{aligned}[t]
    &\big(| \epsilon_{\rm ms} | < 0.07~\text{mag}\big) \;\; \textsc{or} \;\; \\[0.25em] &\big(\epsilon_{\rm ms} > 0.07~\text{mag} \;\; \textsc{and} \;\; \epsilon_{\rm ub} < 0.05~\text{mag}\big).
    \end{aligned}$
\end{enumerate}
The first part of the condition (16) selects the stars on the main sequence, the subgiant branch, and the red giant branch. The second part selects unresolved binaries of approximately equal mass that are formed by main sequence stars. The limits of both conditions are visualised as red and black dashed lines in the right panel of Figure~\ref{cmd}, respectively.

\subsection{Final star selection}\label{final_selection}

In the right panel of Figure~\ref{sky_coordinates}, we show the stars passing through the filters (1-16), excluding the filter in $\psi_2$ coordinate (7). We can see that GD-1 appears as a rectilinear structure consisting of four peaks separated by three gaps. In addition, the leading arm of the stream extends for $\psi_1 \LessSim -45$~deg. Conversely, due to the presence of a significant amount of star contamination, the existence of an extension in the trailing arm for $\psi_1 \GtrSim 25$~deg is unclear. The extremes of the visible stream are limited by the proper motion filters in $\mu_{\psi_{1\ast}}$ space (9-11), which are shown in the bottom panel of Figure~\ref{proper_motions}. These cuts are required to avoid selecting large amounts of foreground contamination in the blue-shaded areas in Figure~\ref{sky_coordinates}. The spur is also visible as a thin, elongated structure parallel to and above the main track of the stream, at about $\psi_1 \Approx -12.5$~deg. This structure is not present in the final selection because the filter in $\psi_2$ (7) eliminates it.

\begin{figure}
    \centering
    \includegraphics[width=1.0\columnwidth]{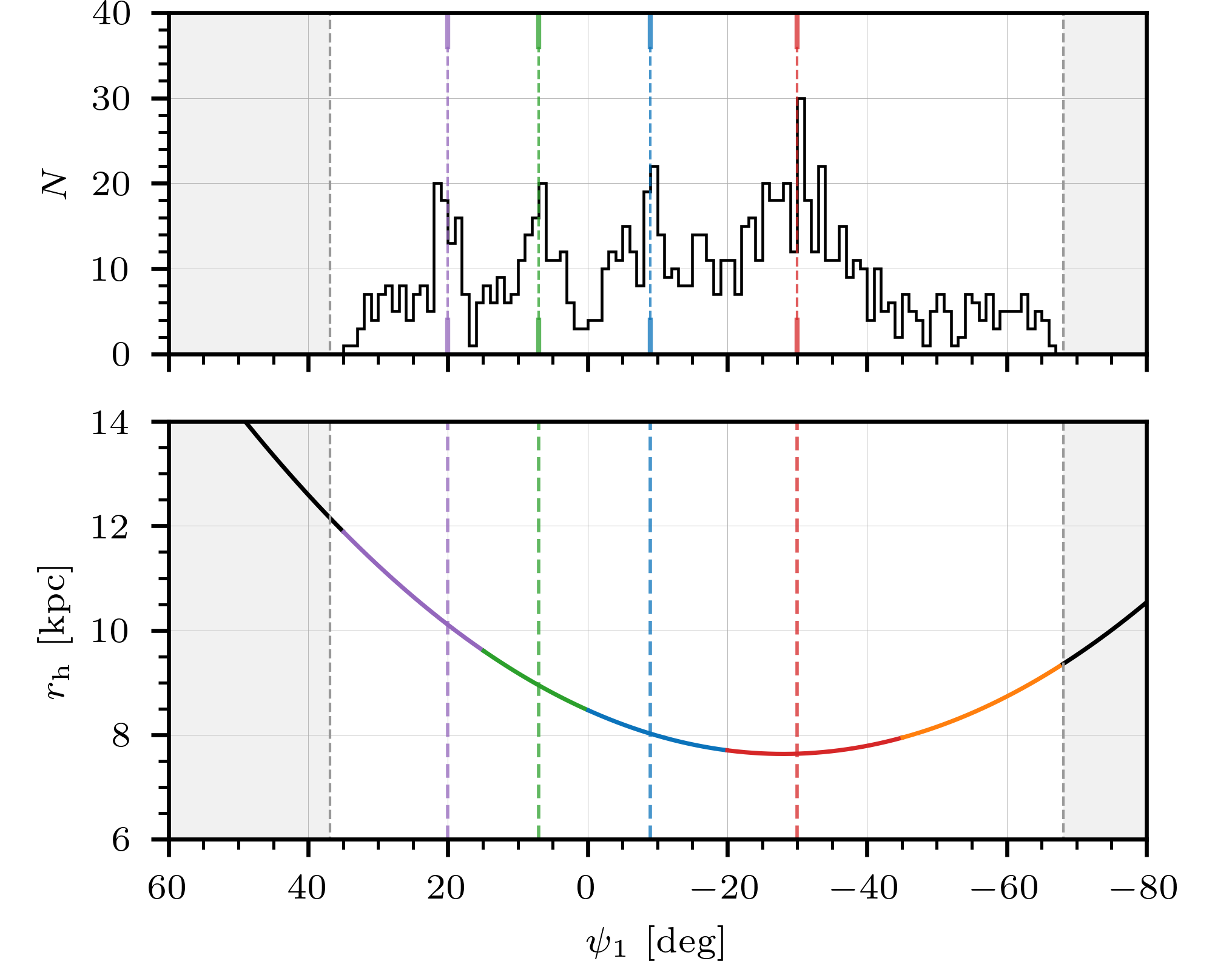}
    \caption{GD-1 star selection consisting of the 938 stars that pass through all filters (1-16). The leading arm of the stream corresponds to $\psi_1<0$~deg. The shaded areas with grey dashed boundaries show the parts of the sky where the filters in $\mu_{\psi_{1\ast}}$ (9-11) remove all the stars. \textit{Top:} Number of stars $N$ against the rotated sky coordinate $\psi_1$ per bin of $1$~deg. The positions of the peaks are marked by coloured, dashed vertical lines. \textit{Bottom:} Heliocentric distance of the GD-1 stream against $\psi_1$. The coloured solid line shows the stream track $P_{r_{\Helio}}$, with each colour representing the width of its corresponding peak. The orange section indicates the extension of the leading arm. Sections with no data are shown in black.}
    \label{hist_phi_1}
\end{figure}

Finally, a total of $938$ stars pass through all filters (1-16) and constitute the GD-1 star selection. The top panel of Figure~\ref{hist_phi_1} shows a histogram of these stars as a function of the rotated sky coordinate $\psi_1$. The three gaps are clearly identifiable, and are located approximately at $\psi_1 \Approx$ 15, 0, $-20$ deg, while the four peaks are at $\psi_1 \Approx$ 20, 7, $-9$, $-30$ deg\footnote{In \citet{2010ApJ...712..260K} rotated sky coordinates, the gaps are located at $\phi_1 \Approx$ $-5.46$, $-20.3$, $-40.1$ deg, and the peaks at $\phi_1 \Approx$ $-0.52$, $-13.4$, $-29.2$, $-50.0$ deg.}. The separation between peaks increases along the stream, as can be seen by the coloured dashed vertical lines marking their positions. The number of stars in each peak is determined by the \text{Gaia} magnitude limit, which varies according to distance. In the bottom panel of Figure~\ref{hist_phi_1}, we show the stream track in heliocentric distance $P_{r_{\Helio}}$. For each peak, the distance $r_{\Helio} \Approx$ 10.1, 9, 8, 7.6~kpc respectively. The apparent width of the peaks in $\psi_1$ is determined by the projected orbit. The bottom panel of the same figure shows how the trailing arm ($\psi_1 > 0$~deg) moves away from the Sun, while the leading arm ($\psi_1 < 0$~deg) approaches it. The colours of the stream track indicate the width of each peak, and the vertical dashed lines mark the position of each peak.

The peak at $\psi_1\Approx-30$~deg (red) is the widest and the most populated, since it is the closest to the Sun. This explains why it appears more clearly defined than the other peaks. In addition, it is also wider in $\psi_2$ coordinate, as shown in the right panel of Figure~\ref{sky_coordinates}. Conversely, the peak at $\psi_1\Approx20$~deg (purple) is the farthest from the Sun. Due to the smaller sample of visible stars and projection distortions, it is unclear whether this peak is wide but poorly defined, or narrow with an extension similar to the leading arm for $\psi < -45$~deg (orange). On the other hand, the two central peaks resemble each other, but the peak at $\psi_1\Approx-9$~deg (blue) appears wider than the peak at $\psi_1\Approx7$~deg (green). Similarly, the two peaks are at different distances and are distorted by the projection of the orbit. Therefore, it is necessary to correct for these distortions in order to determine regularities in the density structure of GD-1.

\section{GD-1 in Angle-Action coordinates}\label{aa_coord}

The angle-action formalism greatly simplifies the geometry of stellar streams \citep[\S3.5][hereafter \citetalias{2008gady.book.....B}]{2008gady.book.....B}. In this system of coordinates, streams appear as rectilinear structures \citep{2011MNRAS.413.1852E, 2014MNRAS.443..423S, 2014ApJ...795...95B, 2015MNRAS.452..301F}. This makes it easier to study their surface density, as projection distortions are minimised. However, it is not possible to precisely determine the angles and actions of the observed GD-1 stream stars due to observational errors \citep{2025MNRAS.539.2718P}. Nevertheless, we can treat the stream as a unidimensional structure, and restrict our analysis to the angle along the stream. This angle can be estimated from the progenitor's orbit, assuming a fiducial potential \citep{2026MNRAS.545f1974P}. In this section, we estimate the angle along the stream of the observed GD-1 stars, and analyse the resulting density structure.

\subsection{Estimation of the angles along the stream} \label{est_angles_stream}

In angle-action coordinates, the orbits of the stars are characterised by three constant actions $J_i$ and three angles $\theta_i$, which vary according to the following equation:
\begin{equation}
 \theta_i\var{t} = \varOmega_i t + \theta_i\var{0},
\end{equation}
where $\varOmega_i$ are the frequencies and the subscript $i$ indicates each dimension. Since $d\varOmega_i/dt=0$, the stars follow uniform rectilinear motions in angle-space. In this context, the angles can therefore be interpreted as the positions of the stars, and the frequencies as their velocities. Here, we focus on the angles and calculate them using the Stäckel fudge method \citep{2012MNRAS.426.1324B}, as implemented in the Python package \texttt{agama} \citep{2019MNRAS.482.1525V}. This method provides a fast estimation of the angles for a general static, spherical or oblate axisymmetric potential. We therefore restrict to an axisymmetric potential model of the Milky Way. We adopt the model used by \citet{2025MNRAS.539.2718P}, which consists of a spheroidal bulge, a Miyamoto-Nagai disc, and a spherical NFW dark halo. This model is similar to \texttt{BovyMWPotential2014} \citep{2015ApJS..216...29B}, but with a more massive halo. We use the potential component implementations from \texttt{agama}, and list their parameters in Table~\ref{MW_table}. Although this potential is not optimised for GD-1, it provides a sufficiently good fit to the stream track within the observed section of the stream.

\begin{table}
\caption[]{Components of the Milky Way model. The density and potential models are defined as in \texttt{agama}. Any unspecified parameters are assigned their default values.}
\begin{center}
\begin{tabular}{llr}
\toprule
\multicolumn{2}{l}{\textbf{Bulge:} \texttt{Spheroid}}\\
\midrule
\texttt{densityNorm}&\units{$10^{6}\,{\rm M}_{\Sun}\,{\rm kpc}^{-3}$}&$5.3$\\
\texttt{scaleRadius}&\units{kpc}&$8$\\
\texttt{gamma}&-&$1.8$\\
\texttt{beta}&-&$1.8$\\
\texttt{outerCutoffRadius}&\units{kpc}&$1.9$\\
\texttt{cutoffStrength}&-&$2$\\
\midrule
\multicolumn{2}{l}{\textbf{Disc}: \texttt{MiyamotoNagai}}\\
\midrule
\texttt{mass}&\units{$10^{10}\,{\rm M}_{\odot}$}&$6.8$\\
\texttt{scaleRadius}&\units{kpc}&$3$\\
\texttt{scaleHeight}&\units{kpc}&$0.28$\\
\midrule
\multicolumn{2}{l}{\textbf{Dark Halo:} \texttt{Spheroid}}\\
\midrule
\texttt{densityNorm }&\units{$10^{6}\,{\rm M}_{\Sun}\,{\rm kpc}^{-3}$}&$9.2$\\
\texttt{scaleRadius}&\units{kpc}&$16$\\
\texttt{gamma}&-&$1$\\
\texttt{beta}&-&$3$\\
\texttt{axisRatioZ}&-&$1$\\
\bottomrule
\end{tabular}
\end{center}
\label{MW_table}
\end{table}

We define the position of the central gap of the stream as the current location of the dissolved progenitor cluster. This position in phase-space is determined by evaluating the stream track polynomials $P_k$ at $\psi_1=0$. We then transform from the coordinates aligned with the stream to the ICRS coordinate system using the inverse of the matrix~\ref{rot_matrix_sky}. The resulting phase-space position is given in Table~\ref{GD1_orb_par_table}. We then convert to Galactocentric coordinates using the position of the Sun given in Appendix~\ref{App4}, and integrate forwards and backwards to obtain the orbit along the leading and trailing arms of the stream. For each star in the final GD-1 selection, we identify the point on the orbit closest to the star and assign its corresponding angles $\theta$ to the star.

The \texttt{agama} library provides with the angle $\theta_i$ for $i\equiv\{r, \phi, z\}$ wrapped within an interval $\theta_i \In \RangeINI{\,0}{2\pi}$. We unwrap the angles such that $\theta_i \In \RangeNI{-\infty}{\infty}$, and apply a translation to locate the current position of the central gap at the origin of the coordinate system. We then apply a rotation to align the stream with the principal axes of symmetry. In Appendix~\ref{App1:aaf}, we specify the rotation matrix and the methodology used to determine it. The resulting angles are named $\Delta\bar{\theta}_i$, where $i=1$ corresponds to the direction along the principal axis of the stream, and $i=2$ and $3$ correspond to the perpendicular directions. In Appendix~\ref{App5}, we show that the expected error in $\Delta\bar{\theta}_1$ estimated using this method is $\LessSim10$~mrad. This is considered negligible since the stream is approximately one radian long.

\begin{table}
\caption[]{Orbital parameters of the GD-1 stellar stream: Phase-space position of the central gap, or current position of the dissolved progenitor, in ICRS coordinate system, where $\mu_{\alpha\ast}\equiv\mu_\alpha\cos\;\!\!\var{\delta}$, and accretion time of the progenitor cluster $T$.}
\begin{center}
\begin{tabular}{llr}
\toprule
\multicolumn{3}{l}{\textbf{Position (ICRS)}}\\
\midrule
$r_{\Helio}$&\units{kpc}&$8.471$\\[0.1em]
$\delta$&\units{deg}&$50.264$\\
$\alpha$&\units{deg}&$168.015$\\
$v_{r_{\Heliosmall}}$&\units{km s$^{-1}$}&$-146.450$\\[0.1em]
$\mu_\delta$&\units{mas yr$^{-1}$}&$-9.493$\\[0.1em]
$\mu_{\alpha\ast}$&\units{mas yr$^{-1}$}&$-7.318$\\[0.1em]
\midrule
\multicolumn{3}{l}{\textbf{Accretion time}}\\
\midrule
$T$&\units{Gyr}&$1.65$\\[0.1em]
\bottomrule
\end{tabular}
\end{center}
\label{GD1_orb_par_table}
\end{table}

\subsection{Density structure}\label{density_structure}

\begin{figure}
    \centering
    \includegraphics[width=1.0\columnwidth]{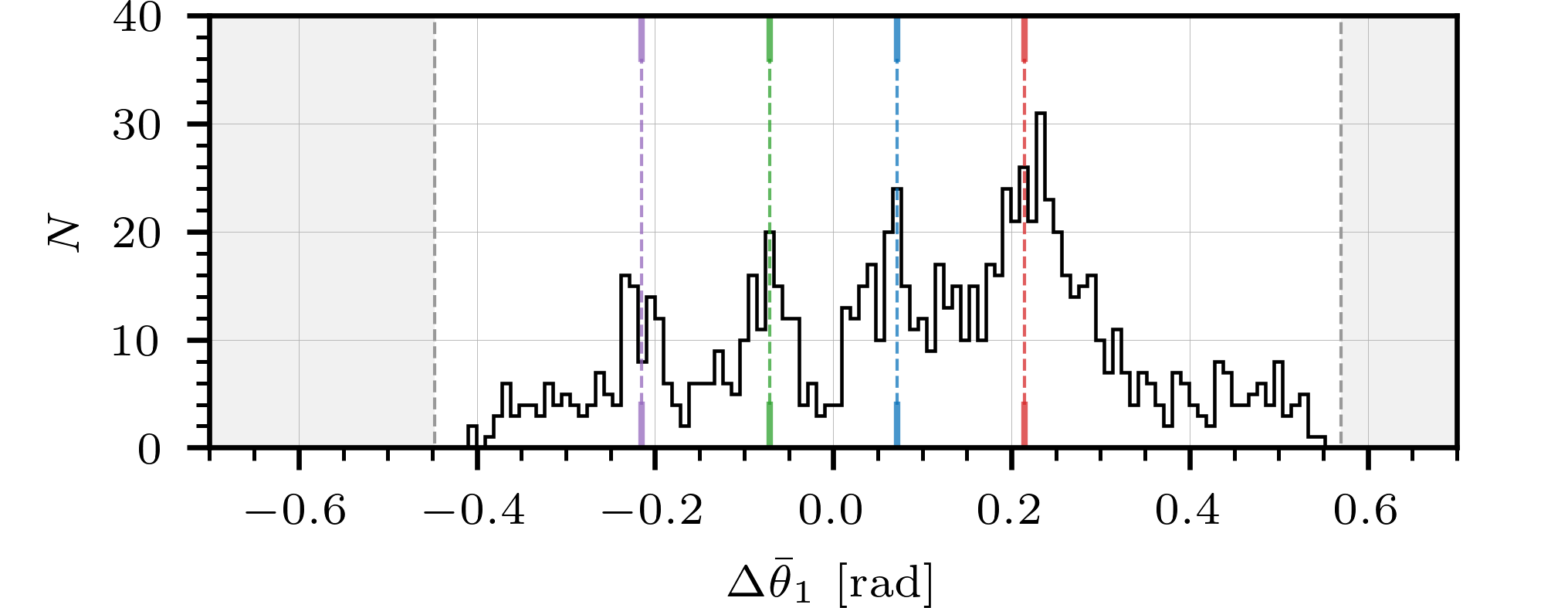}
    \caption{GD-1 star selection consisting of the 938 stars that pass through all filters (1-16). The number of stars $N$ is shown against the angle along the principal axis of the stream $\Delta\bar{\theta}_1$ in bins of approximately $9.52$~mrad. The leading arm of the stream corresponds to $\Delta\bar{\theta}_1>0$~rad. The positions of the peaks are marked by coloured, dashed vertical lines. The shaded areas with grey dashed boundaries show the parts of the sky where the filters in $\mu_{\psi_{1\ast}}$ (9-11) remove all the stars.}
    \label{hist_A1}
\end{figure}

The top panel of Figure~\ref{hist_A1} shows a histogram of the final GD-1 star selection as a function of the angle along the principal axis of the stream $\Delta\bar{\theta}_1$. The positions of the peaks are indicated by vertical dashed lines at $\Delta\bar{\theta}_1 \Approx$ $-0.215$, $-0.072$, 0.072, 0.215~rad. After correcting for projection distortions, the peaks appear to be distributed at regular intervals of approximately $0.143$~rad. In addition, the apparent increase in height of each peak along the stream is consistent with the expectation that peaks of a similar height would appear more populated as the stream approaches the Sun. However, the peak closest to the Sun (red), located at $r_{\Helio} \Approx 7.6$~kpc, is significantly wider and more populated than the adjoining peak (blue), which is narrower and less populated despite being at a similar distance of $r_{\Helio} \Approx 8$~kpc.

The two central peaks (green and blue) appear similar in size, and the difference in stellar population is consistent with an increasing distance of $\Approx 1$~kpc between them. It is unclear whether the outer peaks (purple and red) are similar in size, but the apparent difference could be explained by the distance difference of $\Approx 2.5$~kpc between them. Additionally, the central gap is deeper than the others because the peaks do not overlap. This suggests that the central peak corresponds to the location of the dissolved progenitor cluster. In this case, a position $\Delta\bar{\theta}_1 \Approx 0$~rad would correspond to a symmetry plane of the stream. In the following section, we present a model of a dissolved cluster that aims to explain all these features.

\section{Dynamics of a cluster in dissolution}\label{dyn_cluster}

This section presents a case study of a cluster dissolved by tidal shocks caused by the dark halo of the Milky Way. Our aim is to illustrate the dynamical mechanisms that produce the observed surface density features of GD-1. We therefore focus on the stream, as this reflects the history of the dissolution process and can be compared with the observational data. The model presented here is the best-fitting configuration obtained in Section~\ref{opti_obs}. The properties of the progenitor cluster and its accretion time have been optimised to reproduce the surface density of GD-1. However, the Galactic potential has not been optimised. This limitation will be addressed in future research.

\subsection{The progenitor cluster and its orbit}\label{cluster_orbit}

The initial density distribution of the progenitor cluster is described by a generalised lowered isothermal or King model \citepalias[\S4.3.3c][]{2008gady.book.....B}. This model is characterised by four parameters: the mass $M_{\rm p}$, dimensionless central potential $W_0$, core radius $r_{\rm core}$, and truncation strength $g$. Their values are listed in Table~\ref{progenitor_properties_table}. The mass $M_{\rm p} \simeq 1.752\pd{5}$~M$_{\Sun}$ is similar to that of an average globular cluster, but its size is much larger. Using the Python package \texttt{astro-limepy} \citep{2015MNRAS.454..576G}, we calculate the half-mass radius of the cluster numerically, obtaining $r_{\rm half} \Approx 128$~pc. This is approximately thirty times larger than the average globular cluster. This suggests that this object can be classified as an ultra-faint dwarf galaxy. Using PARSEC, we generate a synthetic stellar population of $N=616\,938$ stars with an age of $12.5$~Gyr and metallicity $\MH = -2.1$, assuming a Kroupa initial mass function corrected for unresolved binaries \citep{2001MNRAS.322..231K, 2002Sci...295...82K}. The initial phase-space positions of the stars relative to the cluster are sampled using \texttt{agama}, assuming that the cluster is in isolation and follows a self-consistent distribution.

\begin{table}
\caption[]{GD-1 progenitor cluster model properties: age, metallicity $\MH$, mass $M_{\rm p}$, and number of stars $N_{\rm s}$. Parameters of the generalised lowered isothermal or King model density profile: dimensionless central potential $W_0$, core radius $r_{\rm core}$, and truncation strength $g$ as defined in \texttt{agama}.}
\begin{center}
\begin{tabular}{lllr}
\toprule
\multicolumn{4}{l}{\textbf{Age and Metallicity}}\\
\midrule
Age&&\units{Gyr}&$12.5$\\
$\MH$&&-&$-2.1$\\
\midrule
\multicolumn{4}{l}{\textbf{Mass and Number of Stars}}\\
\midrule
$M_{\rm p}$&\texttt{mass}&\units{$10^5\,{\rm M}_{\odot}$}&$1.752$\\
$N_{\rm s}$&&-&$616\,938$\\
\midrule
\multicolumn{4}{l}{\textbf{Lowered Isothermal Model} (\texttt{King})}\\
\midrule
$W_0$&\texttt{W0}&-&$6.452$\\
$r_{\rm core}$&\texttt{scaleRadius}&\units{pc}&$41.283$\\
$g$&\texttt{trunc}&-&$1.401$\\
\bottomrule
\end{tabular}
\end{center}
\label{progenitor_properties_table}
\end{table}

According to Section~\ref{est_angles_stream}, the central gap of the stream is considered to be the current position of the dissolved cluster (Table~\ref{GD1_orb_par_table}). Neglecting dynamical friction and self-friction \citep{2020MNRAS.495.4496M}, we integrate the cluster's orbit backwards in time over $T=1.65$~Gyr within the fiducial potential model of the Milky Way (Table~\ref{MW_table}). Since we do not model the accretion process of the cluster, we consider $T$ to be the accretion time, and locate the cluster's centre at the end of the orbit. We then evolve the system forward in time using the \nbody\ code PeTar \citep{2020MNRAS.497..536W}. We assume that the collisional effects do not significantly impact the final results and optimise the PeTar configuration parameters to minimise its execution time. We adopt a time step $\texttt{s}=0.125$ and a mean outer changeover radius $\texttt{r}=0.5$. We have verified that these values do not affect the distribution of stream stars or the dissolution process of the cluster, when compared with more accurate but slower setups.

\begin{figure*}
    \centering
    \includegraphics[width=1.0\textwidth]{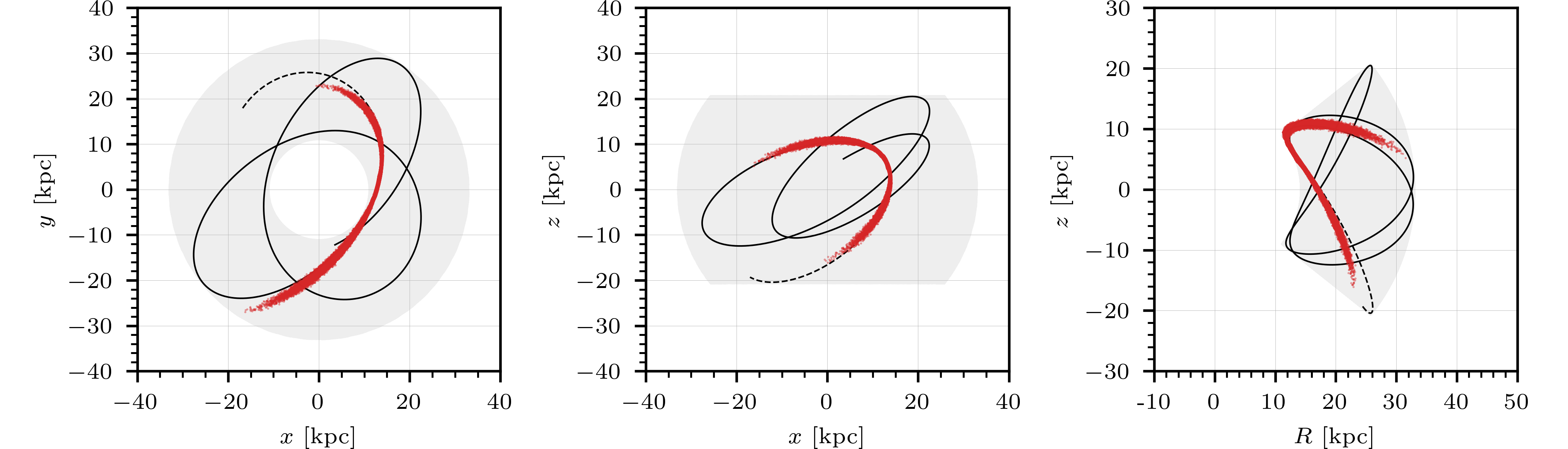}
    \caption{Simulated GD-1 stellar stream (red dots). The solid black line shows the orbit over the last $1.65$~Gyr and the dashed black line shows the future orbit over $350$~Myr. The projection of the volume covered by the entire orbit is shown as a grey shaded area. \textit{Left and Centre:} Galactic plane and plane perpendicular to the disc in Cartesian coordinates. \textit{Right:} Plane perpendicular to the disc in cylindrical coordinates.}
    \label{orbit_and_stream}
\end{figure*}

Figure~\ref{orbit_and_stream} shows several projections of the cluster's orbit on the Galactic plane (left panel) and on a plane perpendicular to the Galactic disc (central and right panel). The orbit since the accretion time $t=-1650$~Myr up to the present time $t=0$ is shown as a solid black line, and its future orbit up to $t=350$~Myr is shown as a dashed black line. The cluster moves in a retrograde orbit, i.e. in the opposite direction to the rotation of the galactic disc. The orbit has a frequency ratio $\Omega_z/\Omega_r \simeq 0.748$, where $r$ is the Galactocentric spherical radius, and $z$ the vertical coordinate. This implies that the cluster is very close to the strong resonance $3/4$, which generates a family of trapped orbits \citepalias[\S3.7.2][]{2008gady.book.....B}. The frequency ratio is very sensitive to the position of the stream track and the Galactic potential. For slightly different values, it is possible that the GD-1 stream progenitor is affected by this resonance in some way. Furthermore, the orbit does not cross the symmetry axis $z$ and the potential model of the Galaxy is slightly oblate. This implies that the orbit is a short-axis tube or \STube. Figure~\ref{orbit_and_stream} shows the projection of the volume covered by the orbit as a grey surface. This area also outlines the positions of the pericentre and the apocentre. Their exact locations are $r_{\rm peri} \simeq 14.25$~kpc and $r_{\rm apo} \simeq 32.94$~kpc.

\subsection{The stellar stream}\label{stellar_stream}

\begin{figure*}
    \centering
    \includegraphics[width=1.0\textwidth]{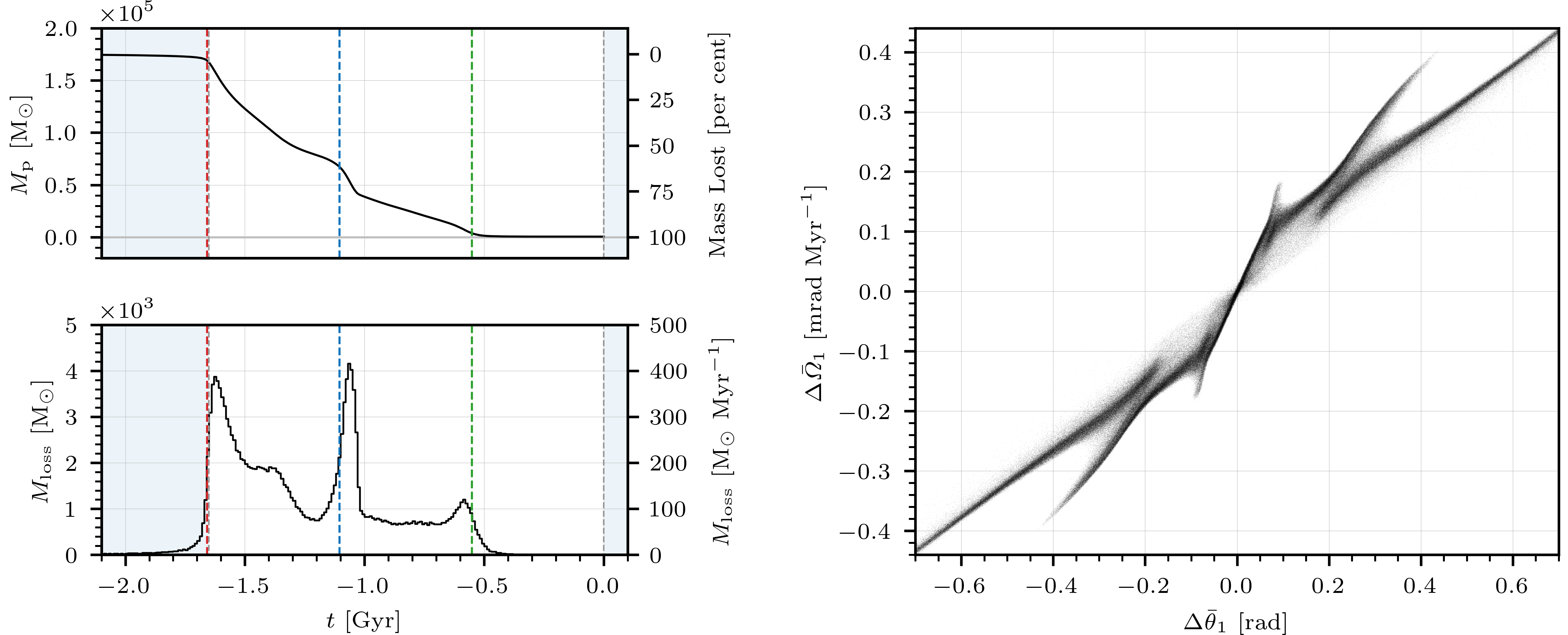}
    \caption{\textit{Top-left:} Mass of the GD-1 progenitor cluster $M_{\rm p}$ as a function of the simulation time $t$. The coloured dashed lines indicate the pericentre times, and the grey dashed lines mark the start and end of the simulation. The shaded areas represent the time before and after the simulation. \textit{Bottom-left:} Histogram of the mass loss as a function of the simulation time in bins of $10$~Myr. The mass loss is larger than zero at the start of the simulation because some of the stars are already unbound when the cluster is introduced into the potential. The vertical lines and shaded areas have the same meaning as in the top-left panel. \textit{Right:} Angle and frequency of the simulated stream stars along the principal axis of the stream relative to the centre of the progenitor cluster $\Delta\bar{\theta}_1$ and $\Delta\bar{\varOmega}_1$.}
    \label{mass_loss_peaks}
\end{figure*}

In general, tidal forces acting on a star cluster increase as it approaches a pericentre. This results in a perturbation that increases the cluster's mass loss and alters its shape. This phenomenon is known as tidal shock. In this simulation, the progenitor cluster experiences three tidal shocks during its orbit. The effects of these shocks are shown in the left panels of Figure~\ref{mass_loss_peaks}. The top-left panel shows the mass of the progenitor cluster $M_{\rm p}$ over time $t$, and the bottom-left panel shows the mass loss $M_{\rm loss}$ in bins of $10$~Myr. The mass loss is estimated in angle-action coordinates by integrating the orbits of the stars backwards in time from their current location up to the centre of the cluster. This method is described in Section~4 of \citet{2025MNRAS.539.2718P}. In both panels, the pericentres are marked with coloured dashed lines, and the start and end of the simulation are marked with grey dashed lines.

The first tidal shock occurs immediately after the cluster is accreted close to the pericentre (red dashed line at $t\simeq-1.66$~Gyr). The mass loss quickly peaks and then stabilises at around half the peak level. A significant fraction of this plateau in mass loss is caused by stars stripped from the outer layers of the cluster. These outer layers are overpopulated because the cluster is generated in isolation. After apocentre ($t\simeq-1.38$~Gyr), the mass loss decreases until the next shock begins. Over the first period, the cluster loses $\Approx50$ per cent of its mass. During the second tidal shock, the mass loss increases again, reaching a maximum approximately $40$~Myr after the pericentre (blue dashed line at $t\simeq-1.11$~Gyr). In this case, the mass loss remains stable at a lower level until the next shock. By the end of this period, the cluster has lost up to $\Approx90$ per cent of its original mass. Finally, the cluster fully dissolves during the last tidal shock just before the pericentre (green dashed line at $t\simeq-0.55$~Gyr). The stripped stars then evolve for a further period until the present day ($t=0$). At this point, the dissolved cluster is near the next pericentre, which occurs at $t\simeq0.6$~Myr. The resulting stream is shown in Figure~\ref{orbit_and_stream} as small red dots.

\begin{figure}
    \centering
    \includegraphics[width=1.0\columnwidth]{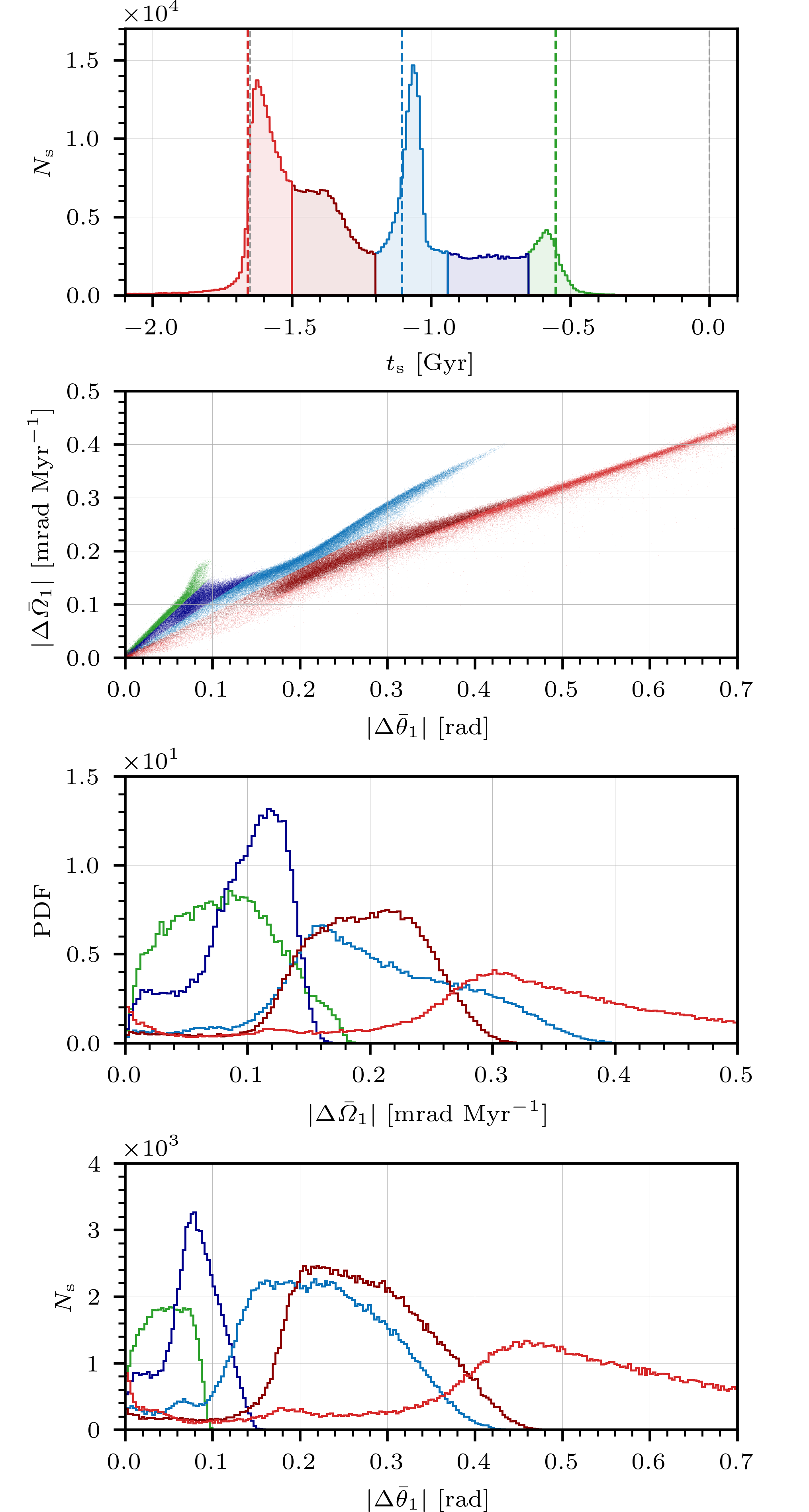}
    \caption{Internal components of the simulated GD-1 stellar stream. The colours indicate the components generated during the first (red), second (blue), and third (green) periods. For the first and second periods, light colours indicate stars stripped during the tidal shock and dark colours indicate stars stripped around the apocentres. \textit{Top:} Number of stars $N_{\rm s}$ as a function of the stripping time $t_{\rm s}$ in bins of $10$~Myr. The coloured dashed lines indicate the pericentre times. The grey dashed lines mark the start and end of the simulation. \textit{Middle-top:} Absolute value of the angle and frequency of the stars along the principal axis of the stream relative to the centre of the cluster $|\Delta\bar{\theta}_1|$ and $|\Delta\bar{\varOmega}_1|$. \textit{Middle-bottom:} Distributions of $|\Delta\bar{\varOmega}_1|$ estimated using a histogram. \textit{Bottom:} Number of stars $N_{\rm s}$ as a function of $|\Delta\bar{\theta}_1|$ in bins of $3.125$~mrad.}
    \label{distributions_A1_F1}
\end{figure}

A clear depiction of the structure of the stream is shown in the right panel of Figure~\ref{mass_loss_peaks}. Here, we plot the angle and frequency of the stars along the principal axis of the stream relative to the progenitor cluster $\Delta\bar{\theta}_1$ and $\Delta\bar{\varOmega}_1$. In this space, the stream has a characteristic diagonal shape. This is because the stars are released from the progenitor cluster at $|\Delta\bar{\theta}_1|\Approx0$, and move along the stream at a constant frequency. Moreover, both arms of the stream are symmetrical, as the only difference between the leading and the trailing arms is the sign of the frequency. In addition, the stream is divided into three internal components. These components are formed by the stars stripped during the periods corresponding to each tidal shock. These periods are defined in terms of the stripping time of the stars $t_{\rm s}$, and are colour-coded in the top panel of Figure~\ref{distributions_A1_F1}. The middle-top panel of the same figure shows the angle-frequency space of the stream stars in the colours corresponding to their stripping period. In this figure, the two arms are shown merged by plotting the modulus of the angles and frequencies.

The first component of the stream is generated after the initial tidal shock, and it is shown in red in Figure~\ref{distributions_A1_F1}. The stripped stars have a broad frequency distribution, as can be seen in the middle-bottom panel. Stars stripped close to the pericentre have larger frequencies on average and therefore move away quickly along the stream (shown in light red). These stars populate the extreme, up to $|\Delta\bar{\theta}_1| \Approx 3.35$~rad, which is not shown in the plots. Conversely, stars stripped close to the apocentre have smaller frequencies, and therefore remain closer to the cluster (shown in dark red). Their frequency dispersion is also smaller, implying that the stars do not expand as quickly and remain closer together, forming a peak. This peak is shown in the bottom panel of the same figure, at about $|\Delta\bar{\theta}_1| \Approx 0.25$~rad.

The component generated after the second tidal shock is shown in blue in Figure~\ref{distributions_A1_F1}. In this case, the cluster's mass is significantly reduced compared to the previous period. Since the mean and standard deviation of the frequency distribution are proportional to the cluster's mass as $M_{\rm p}^{1/3}$ \citep{2013MNRAS.433.1813S}, it follows that the frequencies of the stripped stars in this period are systematically smaller than those in the previous period. Both frequency distributions can be compared in the middle-bottom panel. As previously described, the fastest stars move away from the cluster (shown in light blue). However, their frequency is lower, and they have less time to expand. Consequently, they populate a region similar to that of the previous component's peak. Conversely, stars stripped close to the apocentre remain close together, since their frequency dispersion is smaller (shown in dark blue). These stars constitute the peak at $|\Delta\bar{\theta}_1| \Approx 0.08$~rad, which is shown in the bottom panel.

Figure~\ref{distributions_A1_F1} shows the third component of the stream in green. This component comprises the stars stripped at the beginning of the third tidal shock, as well as those released once the cluster enters in dissolution. The frequency distribution of the stripped stars is narrow because, at the beginning of the tidal shock, the cluster contains only $\Approx 5$ per cent of its original mass. These stars populate the far end of this component, at $|\Delta\bar{\theta}_1| \Approx 0.08$~rad, and overlap with the first half of the inner peak (dark blue). The others are slow stars within the cluster that only start moving along the stream once the cluster's potential becomes negligible. These stars fill the space between the cluster and the inner peak, which roughly corresponds to the interval $|\Delta\bar{\theta}_1| \Approx \RangeNI{0}{0.06}$~rad.

\begin{figure}
    \centering
    \includegraphics[width=1.0\columnwidth]{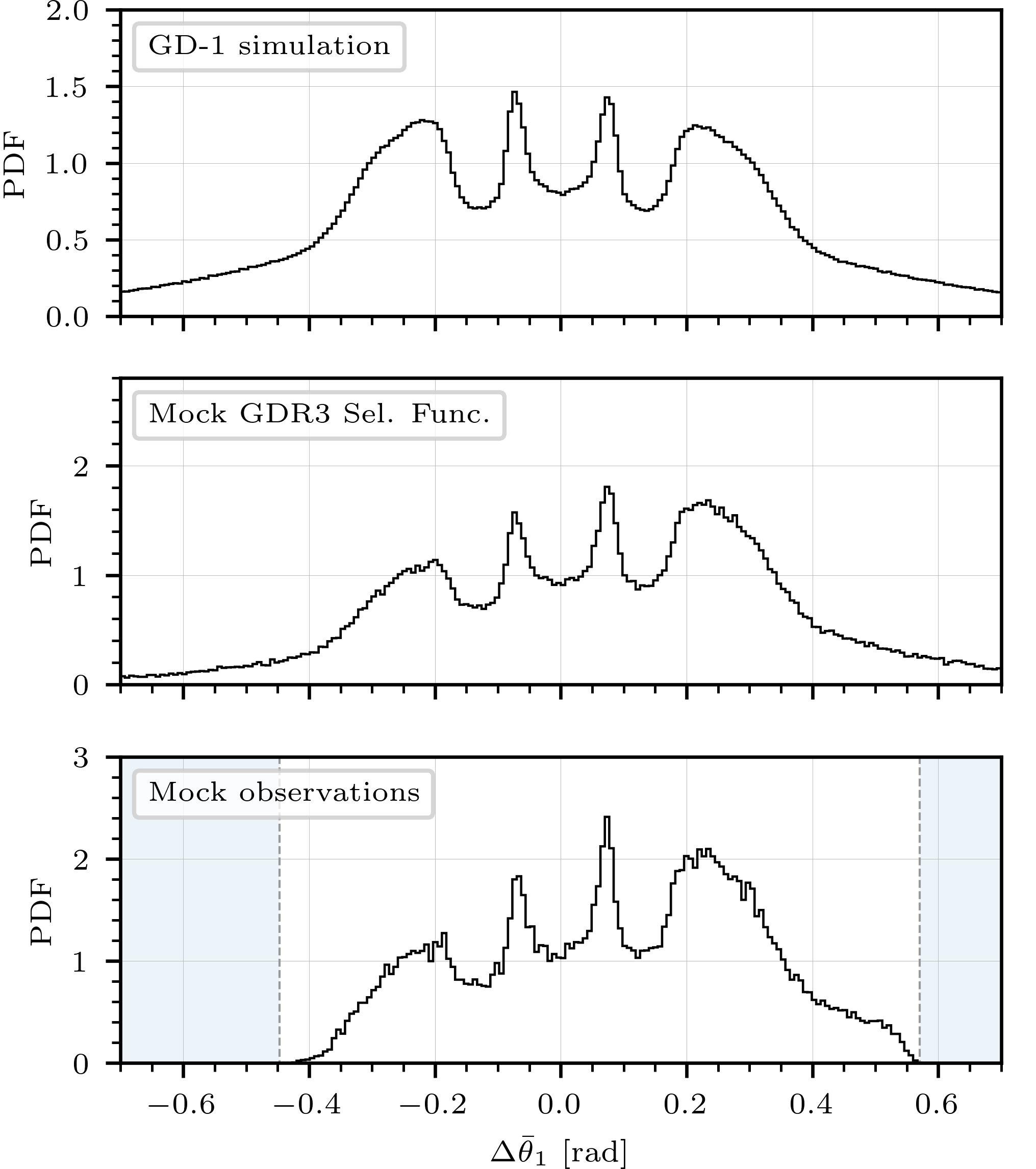}
    \caption{Density of the simulated GD-1 stellar stream along its principal axis relative to the centre of the progenitor cluster $\Delta\bar{\theta}_1$. The PDFs are estimated using histograms of $7$~mrad bins. \textit{Top:} \nbody\ simulation. \textit{Middle:} Stars from the \nbody\ simulation that pass the GDR3 selection function. \textit{Bottom:} Stars from the \nbody\ simulation that pass the GDR3 selection function and the filters (1-16), excluding the filter in $\psi_2$ space (7). The shaded areas with grey dashed
    boundaries show the parts of the sky where the filters in $\mu_{\psi_1}$ (9-11) remove all the stars.}
    \label{A1_mock}
\end{figure}

The total density, which is obtained by adding together all the components, is shown in the top panel of Figure~\ref{A1_mock}. The stream presents four peaks separated by three gaps. The inner peaks, located at $|\Delta\bar{\theta}_1| \Approx 0.075$~rad, correspond to the stars stripped around the apocentre of the second period. The outer peaks, located at $|\Delta\bar{\theta}_1| \Approx 0.225$~rad, are the superposition of the slow stars stripped around the apocentre during the first period, and the fast stars stripped during the second tidal shock. Furthermore, the stream presents extensions for both arms for $|\Delta\bar{\theta}_1| \GtrSim 0.4$~rad, which correspond to the fastest stars stripped during the first tidal shock. The inner peaks are significantly thinner than the outer peaks, but they are all similar in height. In addition, the three gaps are similar in width and depth. In order to compare this density distribution with the observational data from Section~\ref{density_structure}, it is necessary to convolve the \nbody\ simulation with a selection function and observational uncertainties, and apply the selection filters from Section~\ref{selection}. In the following section, we introduce this methodology and create a mock observational catalogue.

\section{Mock observations}\label{mock_obs}

We create a mock observational catalogue based on the \nbody\ simulation of GD-1, incorporating the LS-DR11 photometry and the GDR3 astrometric measurements and selection function. We simulate the properties of the stars as provided in each respective catalogue. First, we convert the absolute magnitudes from PARSEC $M_{\texttt{i}}$, where $\texttt{i}\equiv\{\texttt{G}, \texttt{R}, \texttt{Z}\}$ in the DECam photometric system, to apparent magnitudes using the heliocentric distance from the \nbody\ simulation. We then convert to flux (\texttt{FLUX\_i}) using the inverse of Eq.~\ref{flux_to_m}, assuming ideal transmission coefficients (\texttt{MW\_TRANSMISSION\_i}~$ = 1$). For each band, we estimate the inverse of the flux variance (\texttt{FLUX\_IVAR\_i}) using the polynomial approximations given in Appendix~\ref{App6:flux}. Here, we do not simulate the quality statistics, but set them to values that pass the filters (12-15) defined in Section~\ref{ls_filter}.

In order to simulate the GDR3 observations, we convert from the DECam to \textit{Gaia} photometric system using the polynomial approximations given in Appendix~\ref{App6:phot}. We then use the Python package \texttt{pygaia} to evaluate the GDR3 astrometric and photometric observational uncertainties. We assume that all stars have high-quality measurements that pass the quality filters (1-4) in Section~\ref{gaia_filter}, and apply the \textit{Gaia} selection function using the Python package \texttt{gaiaunlimited}. We use the class \texttt{DR3SelectionFunctionTCG}, which implements an empirical approximation of the GDR3 selection function \citep{2023AandA...669A..55C}. Approximately a six per cent of the stars in the \nbody\ simulation pass through this cut. A histogram of the resulting density along the principal axis of the stream $\Delta\bar{\theta}_1$ is shown in the middle panel of Figure~\ref{A1_mock}. The stream becomes asymmetric, with the leading arm being more populated since it is closer to the Sun, as it is shown in the bottom panel of Figure~\ref{hist_phi_1}.

The final mock observations are generated by sampling each star property under the assumption that they follow Gaussian distributions. The mean is taken from the \nbody\ simulation and the standard deviation is the estimated observational uncertainty. We then apply the same filters described in Section~\ref{selection}. We exclude the filter in $\psi_2$ space (7) because the progenitor's orbit in the fiducial potential does not exactly follow the stream track in sky coordinates. Therefore, applying a narrow cut in $\psi_2$ would eliminate a significant fraction of the stars located far from the progenitor's position. Only around two per cent of the stars in the \nbody\ simulation pass through the selection filters. A histogram of these stars is shown in the bottom panel of Figure~\ref{A1_mock}. The asymmetry of the stream is enhanced since stars in the extension of the trailing arm ($\Delta\bar{\theta}_1\LessSim0.4$~rad) do not pass, whereas a fraction of the extension of the leading arm is visible.

\section{Optimisation of the model using observational data}\label{opti_obs}

In this section, we estimate the properties of the GD-1 progenitor cluster and its accretion time using the surface density of the stream in sky coordinates. We do not optimise the potential of the Galaxy, but use the fiducial model defined in Section~\ref{est_angles_stream}. While this potential provides a good fit of the stream track, it cannot fully reproduce the cluster's orbit in sky coordinates. Section~\ref{discrepancies} provides a detailed description of this discrepancy. We use a Bayesian approach where we maximise the posterior distribution to determine the best-fitting configuration of the free parameters.

Our computational resources are insufficient to perform the optimisation of the free parameters using the PeTar code. We therefore use a different method. We choose a basis-set expansion method or restricted \nbody\ similar to the one used in \citet{2021MNRAS.501.2279V}. In this method, the collisional interactions between stars are neglected and the potential of the stellar system is determined using a set of multipole basis expansion. The stars are then integrated forward within the potential of the host galaxy and the potential of the satellite expressed in terms of the basis expansion. The basis functions are moved forward following a precomputed orbit of the cluster and are updated periodically using the positions of the stars bound to the cluster. We use our own implementation of this method, based on the \texttt{agama} library. We do not impose any symmetry on the basis expansion, and update it every $10$~Myr.

\subsection{Determination of the best-fitting configuration}

We define $\lambda$ as the free parameters of the model, which are the mass $M_{\rm p}$, dimensionless central potential $W_0$, core radius $r_{\rm core}$, and truncation strength $g$ of the initial King model, as well as its accretion time $T$. We use the posterior distribution $p\var{\lambda|d}$ given by the Bayes' theorem:
\begin{equation}\label{bayes}
p\var{\lambda|\:\!d} = \frac{\mathcal{L}\var{d\:\!|\lambda} \, p\var{\lambda}}{p\var{d\:\!}},
\end{equation}
where $d$ is the GD-1 final star selection obtained in Section~\ref{final_selection}. The prior distributions $p\var{\lambda}$ are taken as a positive uniform distributions for $M_{\rm p}$, $W_0$, and $r_{\rm core}$. The prior for the truncation strength is defined within the limits $g \In \RangeNI{0}{3.5}$, while the prior for the accretion time is defined from the present to the adopted age of the cluster $T \In \RangeNI{0}{12.5}$~Gyr. The likelihood function $\mathcal{L}\var{d\:\!|\lambda}$ is defined as:
\begin{equation}\label{likelihood}
\mathcal{L}\var{d\:\!|\lambda} \, \equiv \! \prod_{\psi_1, \psi_2 \in d} \, p_{1}\var{\psi_1|\lambda} \,\, p_{2}\var{\psi_1, \psi_2|\lambda},
\end{equation}
where the product is over all elements of the dataset $d$.

The distribution $p_{1}\var{\psi_1|\lambda}$ is the probability density function (PDF) of the position of the stars along the stream in the rotated sky coordinates. This PDF models the data shown in the top panel of Figure~\ref{hist_phi_1}. On the other hand, $p_{2}\var{\psi_1, \psi_2|\lambda}$ is the distribution of:
\begin{equation}
\Delta\psi_2 \equiv \psi_2 - P_{\psi_2}\var{\psi_1|\lambda},
\end{equation}
where $P_{\psi_2}\var{\psi_1|\lambda}$ is the stream track polynomial. As a consequence that we are not optimising the Galactic potential, we use different polynomials for the data and for the model. For the observational data, we use the polynomial coefficients listed in Table~\ref{track_coef}. For the model, we compute the stream track of the model for each evaluation of the likelihood, following the methodology introduced in Appendix~\ref{App2}. The PDFs are estimated from samples of mock observed stream stars using histograms of $200$ bins. In order to reduce the amount of statistical variability of the estimated PDFs, we merge three samples of mock observed stars. These samples are generated by applying the procedure described in Section~\ref{mock_obs} to three different simulations. The resulting sample contains $\Approx3.7\pd{4}$ stars in total. This number is large enough to completely cover the distributions of observational uncertainties, thereby ensuring that the PDFs have converged to their true values.

The best-fitting configuration $\hat{\lambda}$ is obtained by maximising the posterior distribution. This is achieved by using the Nelder-Mead algorithm implemented in the function \texttt{scipy.optimize.minimize} \citep{2020SciPy-NMeth}, which returns the results listed in Table~\ref{progenitor_properties_table}. This optimisation is performed using the restricted \nbody\ method. In Appendix~\ref{App7}, we compare the best-fitting configuration of the stream simulated using this method and the stream simulated using PeTar. Despite the differences in mass loss along the orbit, the surface density of the stream is approximately the same. Therefore, we assume that the optimisation results obtained using the restricted \nbody\ are reasonably close to those that would be obtained using PeTar. However, all the results presented in this paper are derived from the PeTar simulation, as it is more accurate. Section~\ref{dyn_cluster} presents a detailed study of the best-fitting configuration. Here, we focus on comparing the best-fitting model with the GD-1 final star selection.

\begin{figure}
    \centering
    \includegraphics[width=1.0\columnwidth]{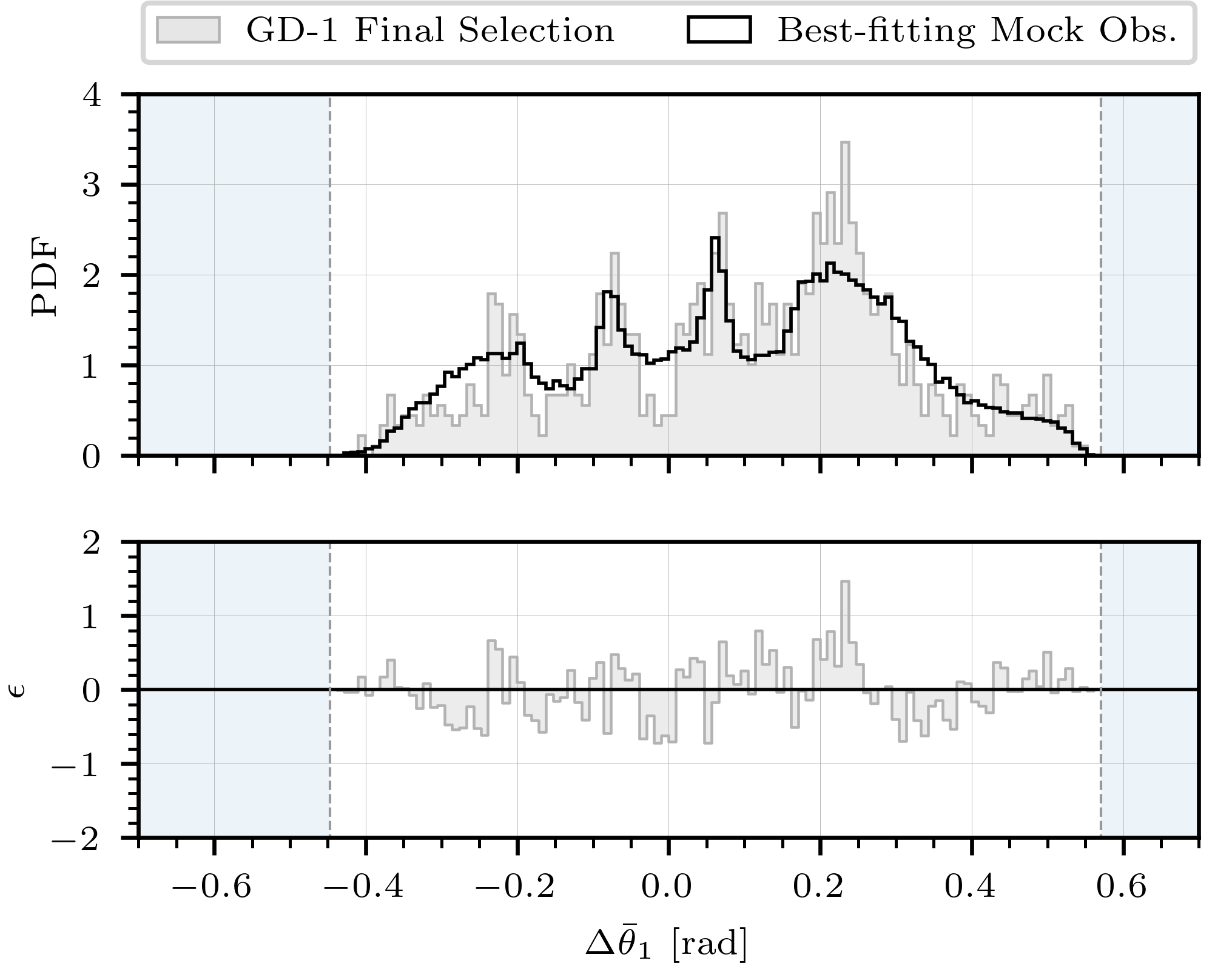}
    \caption{\textit{Top:} Best-fitting model of the density of the GD-1 stream along its principal axis $p_{1}(\Delta\bar{\theta}_1|\hat{\lambda})$ (black). The PDF of the GD-1 final star selection from Section~\ref{density_structure} is shown in shaded grey. Both distributions are estimated with histograms of bins of approximately $9.52$~mrad. \textit{Bottom:} Difference between the observational data and the best-fitting model. In both panels, the position of the dissolved cluster is assumed to be at $\Delta\bar{\theta}_1=0$, and the shaded areas with grey dashed boundaries show the parts of the sky where the filters in $\mu_{\psi_1}$ (9-11) remove all the stars.}
    \label{A1_comparison_mock_obs}
\end{figure}

The top panel of Figure~\ref{A1_comparison_mock_obs} shows the best-fitting model of the density along the principal axis of the stream $p_{1}\var{\Delta\bar{\theta}_1|\hat{\lambda}}$ in black. The PDF of the observational data from Section~\ref{density_structure} is shown in shaded grey. Both distributions are estimated using histograms. The bottom panel shows the difference between the data and the model. The model reproduces the positions of the four peaks and three gaps spaced at regular intervals. It also reproduces the extension of the stream in the leading arm. In addition, the model provides a good fit to the height of the central peaks and a reasonable approximation of the depth of the two outer gaps.

\subsection{Discrepancies between the model and the data}\label{discrepancies}

\begin{figure}
    \centering
    \includegraphics[width=1.0\columnwidth]{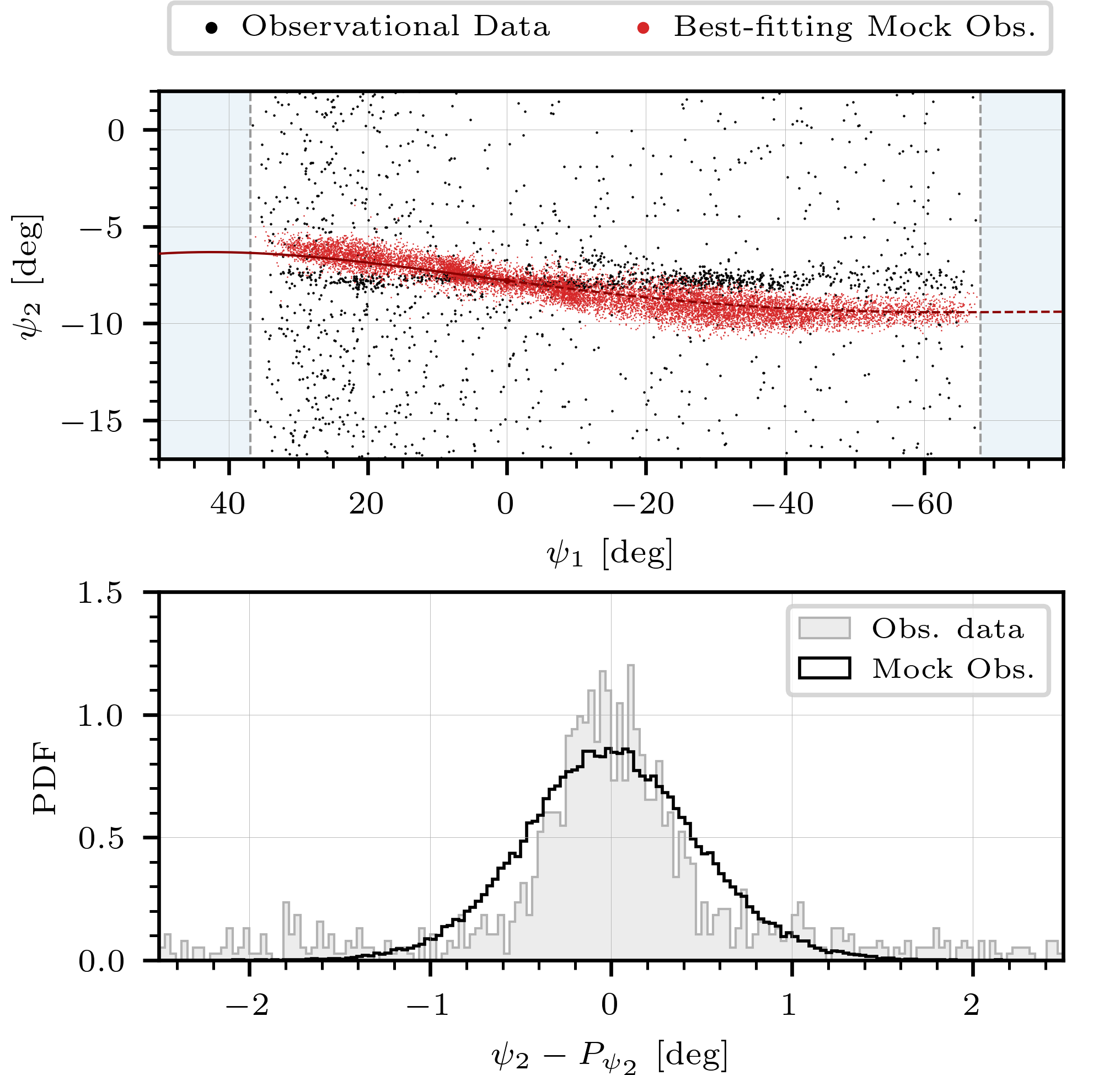}
    \caption{\textit{Top:} The black dots show the sky coordinates aligned with the stellar stream $\psi_1$ and $\psi_2$ of the observed stars passing through the filters (1-16), excluding the filter in the $\psi_2$ (7). The red dots show the best-fitting mock observations of the GD-1 stellar stream. The past orbit of the progenitor cluster is shown as a solid dark red line, and its future orbit is shown as a dashed red line. The shaded areas with grey dashed
    boundaries show the parts of the sky cut by the filters in $\mu_{\psi_1}$ space (9-11). \textit{Bottom:} Histograms of the difference between $\psi_2$ and the stream track $P_{\psi_2}$ of the observed stars (shaded grey histogram) and the best-fitting mock observations of the GD-1 stellar stream (black) in bins of $3.125\pd{-2}$~deg.}
    \label{width_phi_2}
\end{figure}

The greatest discrepancy between the model and the observational data is the width of the stream. The top panel of Figure~\ref{width_phi_2} shows the sky positions of the stars passing through the filters (1-16), excluding the filter in the $\psi_2$ coordinate (7). It also shows the best-fitting mock observations in red. The bottom panel shows the relative width in the $\psi_2$ coordinate with respect to the stream track $P_{\psi_2}$. For the observational data (grey histogram), the polynomial describing the stream track is given in Table~\ref{track_coef}. For the best-fitting mock configuration (black histogram), the polynomial is computed using the method described in Appendix~\ref{App2}. As can be seen in both panels, the mock is significantly wider.

The width of the stream is proportional to the size of the cluster. The cluster cannot be reduced in size because this would cause the stars to become more tightly bound and escape at a lower rate. This would alter the size and location of the peaks and gaps, and could ultimately prevent the cluster from dissolving. Reducing the size and the mass to maintain a similar gravitational binding also affects the density distribution of the stream, as the frequency of the stripped stars is proportional to the cluster's mass, as outlined in Section~\ref{stellar_stream}. Furthermore, the number and frequency of the stream stars is also related to the enclosed mass of the Milky Way at the moment of stripping. In this model, this quantity is not treated as a free parameter, since the potential of the Galaxy is not optimised. The limitations of the adopted potential are evident in the top panel of Figure~\ref{width_phi_2}, where it is shown that the orbit of the progenitor cluster (dark red line) does not follow the stream. Consequently, the mock stream does not fit the data far from the position of the dissolved cluster ($\psi_1=0$). Therefore, it is necessary to study the correlations between the parameters that characterise the cluster and its orbit, and the Milky Way's potential, in order to determine a better-fitting configuration.

The total number of stars in the mock final star selection differs from the observational data. Using five \nbody\ simulations computed with the PeTar code, we estimate that a total of approximately $12\,245\pm80$ stars pass through the filters (1-16). In contrast, the number of observed stream stars in GD-1 is $938$. This implies that the mass required to fit the surface density is $\Approx13$ times larger than the observable stellar mass in the stream. This discrepancy could be alleviated by assuming a different initial mass function than the standard Kroupa function assumed in Section~\ref{cluster_orbit}. Since we are only observing the brighter, high-mass stars, populating the fainter, low-mass stars would contribute to reduce the discrepancy between the model and the observations. Alternatively, this discrepancy could be explained by postulating the existence of dark matter within the cluster. This is consistent with observations of ultra-faint dwarf galaxies, which are dark matter dominated \citep[e.g.][]{2019ARA&A..57..375S}. In this study, we assume that dark matter follows the same density distribution as the stars and behaves as point particles under the influence of gravity. Considering different density distributions for each population or different exotic dynamical effects, such as dark matter self-interactions, may improve the fit of the model.

In addition, there are discrepancies between the best-fitting model and the density along the stellar stream. The most prominent of these is the central gap, which we believe to be the location of the dissolved progenitor cluster. In the observational star sample, this gap appears almost devoid of stars. Conversely, the model populates the gap to nearly half the height of the peak, as can be seen at $\Delta\bar{\theta}_1\Approx0$ in Figure~\ref{A1_comparison_mock_obs}. In the model, the gap is populated by slow stars that remain in the same location relative to the cluster after dissolution. Increasing the velocity dispersion of the stars within the cluster could cause them to leave this location faster. This can be achieved by reducing the cluster's size. However, this would make the stars more tightly bound, which would alter the density of the stream, as discussed previously. An alternative hypothesis is the presence of a high concentration of mass in the centre of the progenitor cluster, such as an intermediate-mass black hole or a cluster of stellar black holes \citep[e.g.][]{2021NatAs...5..957G, 2025MNRAS.538..454R}. In order to maintain the required density distribution for the cluster, this high mass concentration would require a larger velocity dispersion. Similarly, a cuspy distribution of dark matter could play a similar role. Alternatively, the dissolution process could be impacted by an anisotropic velocity distribution of the stars within the cluster. Nevertheless, the effects of a concentrated mass configuration or an anisotropic velocity distribution on the stream and on the cluster dissolution process remain an open problem, and it is uncertain whether these can improve the fit of the model.

Finally, there are slight discrepancies between the model of the two outer peaks and the observational data. The model is slightly wider and underestimates the height of both peaks. This is probably because the model shows an excess of stars stripped before the apocentre of the first period. These stars are shown in dark red in Figure~\ref{distributions_A1_F1}. This excess is a consequence of introducing a cluster generated in isolation into the potential at the start of the simulation. Therefore, introducing the cluster one period earlier would result in a cluster whose outer parts would be depleted of stars at the time of accretion in the present study. The stars stripped one period earlier would populate the extreme parts of GD-1, which are not visible. As we are not realistically modelling the accretion process, these stars could be removed.

\section{Conclusion}\label{conclusion}

The GD-1 stellar stream is an extraordinary dynamical system. Although many stellar streams have been discovered in recent years, GD-1 remains one of the longest and thinnest. Moreover, it is also located close to the Sun, at a distance of approximately $7.6$ to $12$~kpc, in an area of low star contamination. This enabled us to identify $938$ highly likely members of the stream using astrometric data from the \textit{Gaia}-DR3 catalogue and photometry from the DESI Legacy Imaging Surveys-DR11. This star selection confirms that the stream has four density peaks, separated by three underdensities or gaps, and one extension along the leading arm of the stream. The apparent number of stars at the peaks is consistent with their heliocentric distance. However, their exact shape is distorted by projection effects.

We have eliminated these distortions using angle-action coordinates. The corrected data reveals that the four peaks are located at regular intervals along the stream. In addition, the inner peaks resemble each other and are thinner and less populated than the outer peaks. Similarly, the gaps exhibit a high degree of symmetry, with the central gap being deeper than the other two. We believe that such features cannot be explained by stochastic processes, such as collisions with star clusters or dark matter subhalos, nor by perturbations induced by the Galactic bar, for example. Similarly, we believe that chaotic processes, such as a complex accretion event, will never produce the degree of symmetry exhibited by the GD-1 stream.

We therefore propose the following alternative hypothesis: The density variations of GD-1 are caused by the rapid mass loss of a dissolved star cluster. In general, the mass loss of a stellar system increases at pericentre passages due to tidal shocks, and decreases around apocentres. If the stars are weakly bound, the cluster can experience substantial mass reduction in each stripping episode. This directly impacts the velocity distribution of the stripped stars. The velocity of these stars along the stream is proportional to the cluster's mass. As the cluster loses mass, the stripped stars move more slowly and have a smaller velocity dispersion. The velocity distribution also depends on the cluster's position along its orbit. On average, the stars stripped during the tidal shocks have larger velocities and a greater velocity dispersion than the stars stripped around apocentres. These two phenomena in combination result in waves of stars that move along the stream. The fastest stars, which have a large velocity dispersion, move away, whereas the slowest stars, which have a small velocity dispersion, can remain close together for a significant period of time. This process produces the characteristic density variations observed in GD-1.

We simulate this process using the \nbody\ code PeTar, where we optimised the initial density distribution of the cluster and its accretion time. In this model, the progenitor cluster is characterised by a half mass radius $r_{\rm half} \Approx 128$~pc and a mass $M_{\rm p} \simeq 1.752\pd{5}$~M$_{\Sun}$. The cluster is accreted $1.65$~Myr ago, and suffers three tidal shocks, losing $\Approx 90$ per cent of its mass in the first two. Ultimately, the cluster fully dissolves during the third tidal shock. The stream stars then evolve unperturbed until the present time. This model assumes a static, axisymmetric potential model for the Milky Way that has not been optimised for GD-1. A detailed study of the correlations between the parameters of the cluster, its orbit, and the potential of the Galaxy, will constitute the next step in this research.

This model presents several discrepancies with the observational data. Firstly, the simulated stream is significantly wider than the observed stream. This is a consequence of simulating a cluster with a density distribution similar to that of an ultra-faint dwarf galaxy. This is inconsistent with photometric measurements indicating that the stream is metal-poor and chemically homogeneous. Additionally, the dynamical mass required to reproduce the stream density is $\Approx 13$ times larger than the mass inferred from the observed stars. This may suggest the presence of dark matter within the cluster. Furthermore, the central gap, which we identify as the position left by the dissolved cluster, contains too many stars in the model. However, the observations show that it is almost completely devoid of stars. This discrepancy could be explained by the presence of an unseen mass core, possibly an intermediate-mass black hole or a cluster of stellar black holes, as well as a cuspy dark matter halo. This would increase the velocity dispersion of the stars within the cluster. It is possible that faster stars would move away relative from the cluster's position more quickly after its dissolution. Furthermore, the model slightly underestimates the height of the two outer peaks and overestimates their width.

In addition, GD-1 presents several off-track features. The most significant of these are the spur and the cocoon. Assuming that these features are the result of perturbations, our model cannot explain them as our stream is unperturbed. However, it is possible that these features were originated in a complex accretion event that is not being simulated. It is also possible, that these moving groups are related to a strong orbital resonance, that they are following a slightly different orbit than the stream, or that they belong to larger foreground stellar groups. In order to investigate these possibilities, it is necessary to focus the selection of stars, not only in the stream, but also in its surroundings. In the near future, the observations will be significantly improved by using data from the recently released \textit{Gaia}-DR4 catalogue and upcoming spectroscopic surveys, such as DESI-DR2. In particular, including radial velocities in the selection methodology would significantly improve the results by reducing the number of stellar contaminants almost to zero.

All these characteristics make the GD-1 stellar stream an even more extraordinary dynamical system than other similar stellar systems. In general, due to the long timescales of interactions, stellar systems only offer a static view, even when they are in disequilibrium. However, in the case of GD-1, we can observe $\Approx1.5$~Gyr of its past evolution. This past evolution is encoded in the stream, which is a record of its recent interactions with the Milky Way and the dissolution process of the progenitor cluster. This makes the GD-1 stellar stream an excellent laboratory for testing our understanding of dynamics and determining the existence and properties of dark matter.

%%%%%%%%%%%%%%%%%%%%%%%%%%%%%%%%%%%%%%%%%%%%%%%%%%

\section*{Acknowledgements}

This work is supported by the National Natural Science Foundation of China (NSFC) (12573022, 12273021, 12595312), National Key R\&D Program of China (2023YFA1607800, 2023YFA1607801, 2023YFA1605600, 2023YFA1605601), 111 project (No. B20019), and the science research grants from the China Manned Space Project (No. CMS-CSST-2025-A04). We also acknowledge the Yangyang Development Fund.

The computation of this work is done on the Gravity supercomputer at the Department of Astronomy, Shanghai Jiao Tong University (SJTU).

%%%%%%%%%%%%%%%%%%%%%%%%%%%%%%%%%%%%%%%%%%%%%%%%%%

\section*{Data Availability}

The Python packages \texttt{fnc} and \texttt{gd1} containing the codes used in this paper are available on Codeberg: \url{https://codeberg.org/cgpalau-astro}. The following data files are available on Zenodo: \url{https://zenodo.org/records/24887522}:
\begin{enumerate}
 \setlength\itemsep{0.35em}
 \item Final star selection
 \item PeTar \nbody\ simulation
\end{enumerate}

%%%%%%%%%%%%%%%%%%%%%%%%%%%%%%%%%%%%%%%%%%%%%%%%%%

\section*{Software}

The following Tools and Python \texttt{packages} are used in this research:
\begin{center}
\begin{tabular}{lp{3.6cm}r}
\textbf{Package} & \textbf{Reference} & \textbf{Version}\\[0.15cm]

\texttt{agama} & \citet{2019MNRAS.482.1525V} & \href{https://github.com/GalacticDynamics-Oxford/Agama}{1.0.159} \\[0.125cm]

\texttt{astro-limepy} & \citet{2015MNRAS.454..576G} & \href{https://github.com/mgieles/limepy}{1.2} \\[0.125cm]

\texttt{gaiaunlimited} & \mbox{\citet{2023AandA...669A..55C}} & \href{https://github.com/gaia-unlimited/gaiaunlimited}{0.3.2} \\[0.125cm]

\texttt{numpy} & \citet{harris2020array} & \href{https://github.com/numpy/numpy}{1.26.4} \\[0.125cm]

\textsc{PeTar} & \citet{2020MNRAS.497..536W} & \href{https://github.com/lwang-astro/PeTar}{1268\_298} \\[0.125cm]

\texttt{pygaia} & - & \href{https://github.com/agabrown/PyGaia}{3.2.2} \\[0.125cm]

\texttt{scipy} & \citet{2020SciPy-NMeth} & \href{https://github.com/scipy/scipy}{1.16.0} \\[0.125cm]
\end{tabular}
\end{center}



\bibliographystyle{mnras}
\bibliography{bib/references.bib}

%%%%%%%%%%%%%%%%%%%%%%%%%%%%%%%%%%%%%%%%%%%%%%%%%%

%%%%%%%%%%%%%%%%% APPENDICES %%%%%%%%%%%%%%%%%%%%%

\clearpage
\appendix
%%%%%%%%%%%%%%%%%%%%%%%%%%%%%%%%%%%%%%%%%%%%%%%%%%%%%%%%%%%%%%%%%%%%%%%%%%%%%%

\section{Rotation matrices}\label{App1}

\subsection{Sky coordinates}\label{App1:sky}

The rotation from the ICRS sky coordinates ($\delta, \alpha$) to the sky coordinates aligned with the stream ($\psi_1, \psi_2$) is given by the following expression:
\begin{equation}\label{sky_R}
\begin{pmatrix}
\cos\svar{\psi_1} \cos\svar{\psi_2} \\
\sin\svar{\psi_1} \cos\svar{\psi_2} \\
\sin\svar{\psi_2}\\
\end{pmatrix}
= R \times
\begin{pmatrix}
\cos\svar{\alpha} \cos\svar{\delta} \\
\sin\svar{\alpha} \cos\svar{\delta} \\
\sin\svar{\delta}\\
\end{pmatrix}.
\end{equation}
The rotation matrix $R$ is expressed in terms of the Euler angles $\alpha_x, \alpha_y \in \RangeNI{-\pi/2}{\pi/2}$ and $\alpha_z \in \RangeNI{0}{2\pi}$. It is estimated by minimising the following loss function:
\begin{equation}
 L\var{\alpha_x, \alpha_y} \equiv \sum \big(\psi_2 - \mean\svar{\psi_2}\big)^2,
\end{equation}
where the summation is defined for all stream stars and $\psi_2$ is computed using Eq.~\ref{sky_R} fixing the value of $\alpha_z=0$. The optimal values obtained for the angles are $(\alpha_x, \alpha_y)\simeq(0.456, -1.108)$~rad. Then, a horizontal rotation of $\alpha_z\simeq-2.923$~rad is included to position the stream's central gap at the origin of coordinates. The resulting matrix is:
\begin{equation}\label{rot_matrix_sky}
R \simeq \begin{pmatrix}
          -0.52122266 & \s{3}\phantom{-}0.19428701 & \s{3}\phantom{-}0.83101113\:\\
\phantom{-}0.28837216 & \s{3}          -0.87637206 & \s{3}\phantom{-}0.38576355\:\\
\phantom{-}0.80322378 & \s{3}\phantom{-}0.44070918 & \s{3}\phantom{-}0.40075801\:\\
\end{pmatrix}.
\end{equation}

\subsection{Angle-Action coordinates}\label{App1:aaf}

The rotation matrix $R$ from the angle-action coordinates relative to the progenitor cluster ($\Delta\theta, \Delta J$) to the angle-action coordinates aligned with the principal axes of the stellar stream ($\Delta\bar{\theta}, \Delta\bar{J}$) is estimated from the \nbody\ simulation in Section~\ref{dyn_cluster}, following the method described in Appendix~F of \citet{2025MNRAS.539.2718P}. The resulting rotation matrix is:
\begin{equation}
R \simeq \begin{pmatrix}
\phantom{-}0.68166462 & \s{3}\phantom{-}0.49719083 & \s{3}\phantom{-}0.53678173\:\\
          -0.66218767 & \s{3}\phantom{-}0.73126292 & \s{3}\phantom{-}0.16359105\:\\
          -0.31119261 & \s{3}          -0.46696447 & \s{3}\phantom{-}0.82770970\:\\
\end{pmatrix}.
\end{equation}

%%%%%%%%%%%%%%%%%%%%%%%%%%%%%%%%%%%%%%%%%%%%%%%%%%%%%%%%%%%%%%%%%%%%%%%%%%%%%%

\section{GD-1 stream track}\label{App2}

The polynomials that define the stream track are given by the following expression:
\begin{equation}\label{poly_track}
 P_k\var{\psi_1} \equiv \sum_{n=0} c_n \:\! \psi_1^n \hfill -90 < \psi_1 < 60 \,\,\,\text{deg,}
\end{equation}
where $k\equiv\{r_{\Helio}, \psi_2, v_{r_{\Heliosmall}}, \mu_{\psi_{2}}, \mu_{\psi_{1\ast}}\}$. The numerical values of the coefficients $c_n$ for the rotated sky coordinate $\psi_2$ and the proper motions, $\mu_{\psi_2}$ and $\mu_{\psi_{1\ast}}$, are determined iteratively from the final stream star selection (Section~\ref{final_selection}). The radial velocities of the stream stars $v_{r_{\Heliosmall}}$ are taken from the measurements\footnote{\url{https://zenodo.org/records/23599156}} of \citet{2026arXiv260420958J}. In these cases, the data are fitted using a least squares algorithm implemented by the method \texttt{numpy.polynomial.Polynomial.fit} \citep{harris2020array}. In the case of the Heliocentric distance $r_{\Helio}$, the stream track is determined by the methodology given in Appendix~\ref{App3}. The numerical values of all the coefficients are listed in Table~\ref{track_coef}.

\begin{table*}
\caption[]{Numerical values of the GD-1 stream track polynomial coefficients defined in Eq.~\ref{poly_track} for each phase-space coordinate.}
\begin{center}
\begin{tabular}{llrrrr}
\toprule
\multicolumn{2}{l}{$\bm{k}$} & \multicolumn{1}{|c|}{$\bm{c_0}$} & \multicolumn{1}{|c|}{$\bm{c_1}$} & \multicolumn{1}{|c|}{$\bm{c_2}$} & \multicolumn{1}{|c|}{$\bm{c_3}$} \\
\midrule
$r_{\Helio}$ & \units{kpc} & $8.4711\pd{0}$ & $6.0164\pd{-2}$ & $1.0744\pd{-3}$ & \\
$\psi_2$ & \units{deg} & $-7.7881\pd{0}$ & $1.6206\pd{-3}$ & $4.1722\pd{-5}$ & $2.2961\pd{-7}$\\
$v_{r_{\Heliosmall}}$ & \units{km s$^{-1}$} & $-1.4643\pd{2}$ & $-6.2663\pd{+0}$ & $2.7779\pd{-2}$ & $3.9495\pd{-4}$\\
$\mu_{\psi_2}$ & \units{mas yr$^{-1}$} & $-3.1527\pd{0}$ & $7.7987\pd{-3}$ & $4.5752\pd{-4}$ & $2.0387\pd{-6}$\\
$\mu_{\psi_{1\ast}}$ & \units{mas yr$^{-1}$} & $-1.1549\pd{1}$ & $1.2571\pd{-1}$ & $1.7228\pd{-3}$ & $-1.1862\pd{-5}$\\
\bottomrule
\end{tabular}
\end{center}
\label{track_coef}
\end{table*}

%%%%%%%%%%%%%%%%%%%%%%%%%%%%%%%%%%%%%%%%%%%%%%%%%%%%%%%%%%%%%%%%%%%%%%%%%%%%%%

\section{GD-1 distance estimation}\label{App3}

The GD-1 distance track is estimated from the photometric distances of a sample of stream stars. We restrict to the subgiant branch stars within the following boundaries: $0.314 < \gz < 0.669$~mag and $r < 18.46$~mag. For each star, we calculate the absolute magnitude $M_r$ that corresponds to its colour index $\gz$ using an isochrone obtained from PARSEC with metallicity $\MH = -2.1$~dex and age $= 12.5$~Gyr. We have added a correction factor of $\Delta_{\gz} \simeq 0.035$~mag to improve the fit of the isochrone to the main sequence stars. We then transform the distance modulus to Heliocentric radius $r_{\Helio}$ and perform a fit using the \texttt{numpy.polynomial.Polynomial.fit} method. Using a sigma-clipping algorithm, we eliminate the outliers and repeat the fit. The resulting coefficients of the polynomial $P_{r_{\Helio}}$ are provided in Table~\ref{track_coef}.

%%%%%%%%%%%%%%%%%%%%%%%%%%%%%%%%%%%%%%%%%%%%%%%%%%%%%%%%%%%%%%%%%%%%%%%%%%%%%%

\section{Sun's phase-space position}\label{App4}

To transform between the ICRS and the Galactocentric coordinate systems, we use the mean values of the observational estimates of the Sun's position and velocity listed in Table~\ref{Sun_table}. The position is given in Galactocentric cylindrical coordinates, and the velocity vector components are given with respect to the Local Standard of Rest, where $U$ points towards the Galactic centre, $V$ is positive in the direction of the Sun's rotation (clockwise when viewed from the north Galactic Pole) and $W$ is positive towards the north Galactic pole.

\begin{table}
\caption[]{Phase-space position of the Sun.}
\begin{center}
\begin{tabular}{lllc}
\toprule
\multicolumn{3}{l}{\textbf{Sun}}&\textbf{Ref.}\\
\midrule
$R$&\units{kpc}&$8.275\pm0.042$&[1]\\
$z$&\units{pc}&$20.8\pm0.3$&[2]\\
$v_{\SunU}$&\units{km s$^{-1}$}&$11.10\pm1.25$&[3]\\
$v_{\SunV}$&\units{km s$^{-1}$}&$12.24\pm2.05$&[3]\\
$v_{\SunW}$&\units{km s$^{-1}$}&$7.25\pm0.62$&[3]\\
\bottomrule
\end{tabular}
\end{center}
\begin{tabular}{l}
\textbf{References:}\\
\text{[1]}: \citet{2021AandA...647A..59G}\\
\text{[2]}: \citet{2019MNRAS.482.1417B}\\
\text{[3]}: \citet{2010MNRAS.403.1829S}\\
\end{tabular}
\label{Sun_table}
\end{table}

%%%%%%%%%%%%%%%%%%%%%%%%%%%%%%%%%%%%%%%%%%%%%%%%%%%%%%%%%%%%%%%%%%%%%%%%%%%%%%

\section[Expected error in angle along the stream]{Expected error in $\bm{\Delta\bar{\theta}_1}$}\label{App5}

\begin{figure}
    \centering
    \includegraphics[width=1.0\columnwidth]{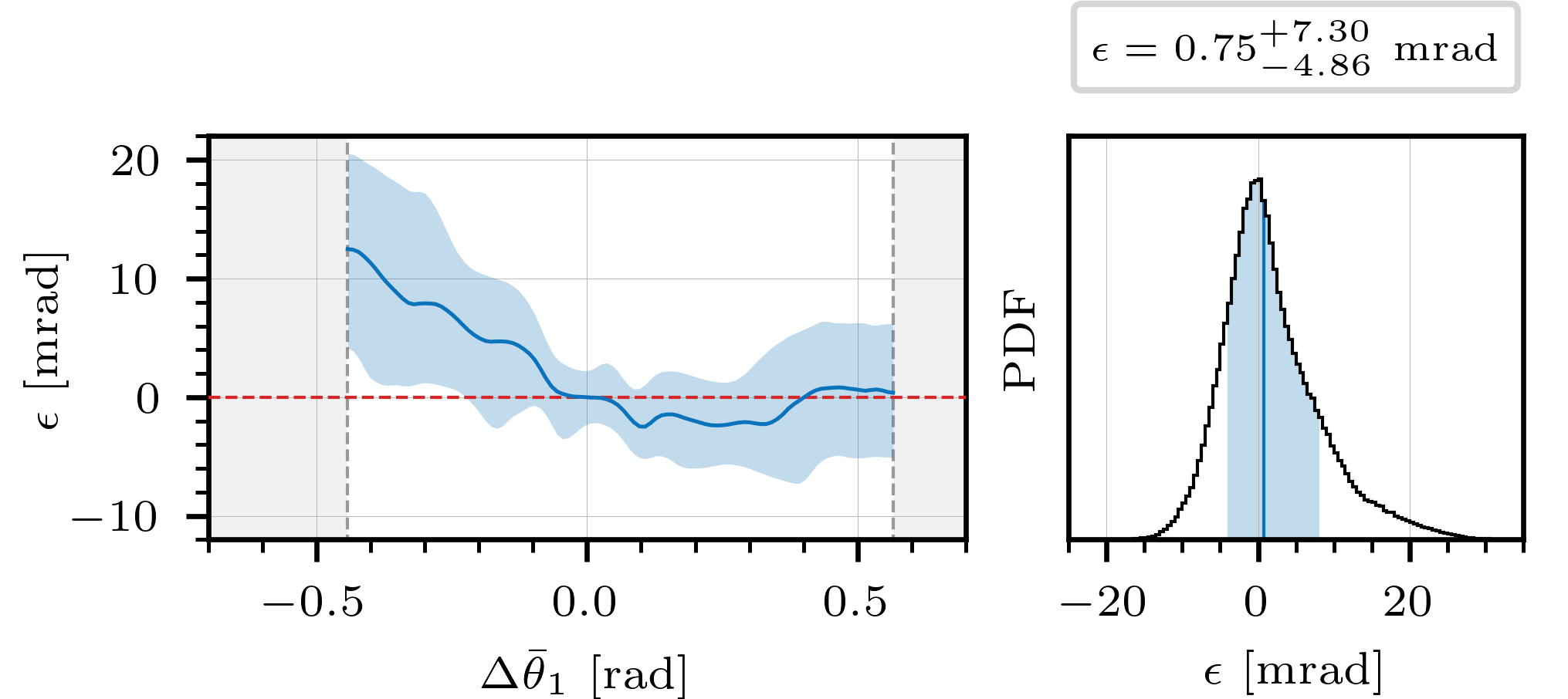}
    \caption{Distributions of errors $\epsilon$, defined in Eq.~\ref{def_err}, for the stars in the \nbody\ simulation from Section~\ref{dyn_cluster}. The blue lines with shaded areas show the median and $1\sigma$-levels of the error distribution. \textit{Left:} Error distribution $\epsilon$ as a function of the angle along the principal axis of the stream $\Delta\bar{\theta}_1$. The horizontal red dashed line marks $\epsilon=0$, and the shaded areas with grey dashed boundaries show the parts of the sky where the filters in $\mu_{\psi_{1\ast}}$ (9-11) remove all the stars. \textit{Right:} Histogram of the errors $\epsilon$.}
    \label{A1_error}
\end{figure}

Given the \nbody\ simulation of the stream in Section~\ref{dyn_cluster}, we compare the angles of the simulated stars along the principal axis of the stream $\Delta\bar{\theta}_1$ with their estimate from the orbit of the progenitor cluster $\Delta\bar{\theta}_{1 \rm orb}$, obtained using the method described in Section~\ref{est_angles_stream}. For each simulated star, we define the error $\epsilon$ as:
\begin{equation}\label{def_err}
 \epsilon \equiv \Delta\bar{\theta}_{1 \rm orb} - \Delta\bar{\theta}_1
\end{equation}
The left panel of Figure~\ref{A1_error} shows the median and the $1\sigma$-levels of the error distribution as a function of $\Delta\bar{\theta}_1$. The estimates from the orbit are compatible with the exact value along the leading arm of the stream ($\Delta\bar{\theta}_1 > 0$) and systematically deviate up to $\Approx10$~mrad for the trailing arm ($\Delta\bar{\theta}_1 < 0$). Most of the stars are located within the interval $\Delta\bar{\theta}_1 \Approx \RangeNI{-0.25}{0.25}$~mrad, where the average error is smaller. This implies that the distribution of errors is dominated by these stars, as shown by the histogram in the right panel of Figure~\ref{A1_error}. The expected error for the GD-1 stars is $0.75^{+7.30}_{-4.86}$~mrad, which is about two orders of magnitude smaller than the length of the stream.

%%%%%%%%%%%%%%%%%%%%%%%%%%%%%%%%%%%%%%%%%%%%%%%%%%%%%%%%%%%%%%%%%%%%%%%%%%%%%%

\newpage

\section{Empirical polynomial relations}\label{App6}

\subsection{Flux and inverse flux variance}\label{App6:flux}

Given the flux of a star $f_i$, where $i$ refers to the $g$, $r$, and $z$ bands in the DECam photometric system, its corresponding inverse of the flux variance $\variance\!\var{f_i}^{-1}$ is given by the following polynomial approximations:
\begin{equation}\label{poly_flux_ivar}
 \variance\!\var{f_i}^{-1} = \sum_{n=0} c_n \:\! f_i^n,
\end{equation}
where the coefficients $c_n$ are determined by fitting the observed properties of the GD-1 final star selection from Section~\ref{final_selection}. The fit is performed using the \texttt{numpy.polynomial.Polynomial.fit} method by applying an iteration of a sigma-clipping algorithm to eliminate outliers. The resulting coefficients are provided in Table~\ref{flux_ivar_coef}.

\begin{table}
\caption[]{Numerical values of the polynomial coefficients defined in Eq.~\ref{poly_flux_ivar}, which relate the flux to the inverse of the flux variance $\variance\!\var{f_i}^{-1}$ in the DECam photometric system.}
\begin{center}
\begin{tabular}{llll}
\toprule
& \multicolumn{1}{|c|}{\bm{$\variance\!\var{f_g}^{-1}$}} & \multicolumn{1}{|c|}{\bm{$\variance\!\var{f_r}^{-1}$}} & \multicolumn{1}{|c|}{\bm{$\variance\!\var{f_z}^{-1}$}} \\
& \multicolumn{1}{|c|}{\units{nanomaggy$^{-2}$}} & \multicolumn{1}{|c|}{\units{nanomaggy$^{-2}$}} & \multicolumn{1}{|c|}{\units{nanomaggy$^{-2}$}} \\
\midrule
$\bm{c_0}$ & $\phantom{-}3.0508\pd{+2}$ & $\phantom{-}1.1752\pd{+2}$ & $\phantom{-}9.3605\pd{+1}$\\
$\bm{c_1}$ & $-5.2941\pd{+0}$ & $-1.2276\pd{+0}$ & $-6.8896\pd{-1}$\\
$\bm{c_2}$ & $\phantom{-}3.8298\pd{-2}$ & $\phantom{-}5.4400\pd{-3}$ & $\phantom{-}2.2807\pd{-3}$\\
$\bm{c_3}$ & $-1.1001\pd{-4}$ & $-9.5378\pd{-6}$ & $-3.1122\pd{-6}$\\
$\bm{c_4}$ & $\phantom{-}1.0705\pd{-7}$ & $\phantom{-}5.6419\pd{-9}$ & $\phantom{-}1.4450\pd{-9}$\\
\bottomrule
\end{tabular}
\end{center}
\label{flux_ivar_coef}
\end{table}

\subsection{DECam to \textit{Gaia} photometry}\label{App6:phot}

We transform from \textit{Gaia} $G$, $\BP$, and $\RP$ absolute magnitudes to DECam $M_r$, $M_g$, and $M_z$ absolute magnitudes using the following polynomial relations:
\begin{multline}
M_r \simeq 0.2677 + 0.895\,(G) + 0.0141\,(G)^2 \\ \hfill 0.77 <G<5.23~{\rm mag},
\end{multline}
\begin{multline}
M_g \simeq 0.3132 + 0.6365\,(\BP) + 0.1226\,(\BP)^2 - 0.0120\,(\BP)^3 \\ \hfill 1.31 <\BP<5.57~{\rm mag},
\end{multline}
\begin{multline}
M_z \simeq -0.2395 + 1.0870\,(\RP) - 0.0556\,(\RP)^2 + 0.0077\,(\RP)^3 \\ \hfill 0.51 <\RP<5.15~{\rm mag}.
\end{multline}
The coefficients of these polynomials are obtained using the same methodology than the coefficients in Eq.~\ref{poly_flux_ivar}.

%%%%%%%%%%%%%%%%%%%%%%%%%%%%%%%%%%%%%%%%%%%%%%%%%%%%%%%%%%%%%%%%%%%%%%%%%%%%%%

\section[Comparison between PeTar and RN-body codes]{Comparison between PeTar and R$\bm{N}$-body codes}\label{App7}

\begin{figure*}
    \centering
    \includegraphics[width=1.0\textwidth]{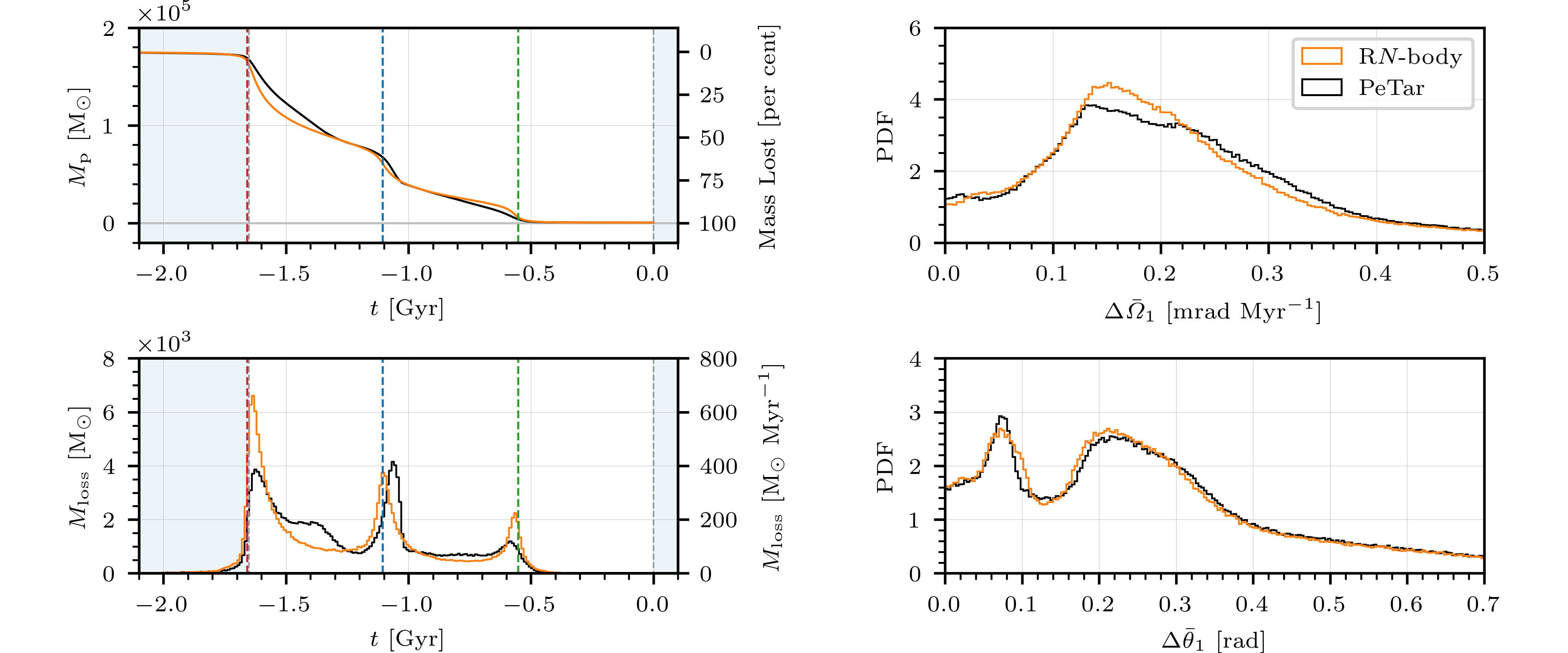}
    \caption{Comparison between the GD-1 stellar stream obtained for the best-fitting configuration using PeTar (black) and the restricted \nbody\ method (orange). \textit{Top-left:} Mass of the GD-1 progenitor cluster $M_{\rm p}$ as a function of the simulation time $t$. The coloured dashed lines indicate the pericentre times, and the grey dashed lines mark the start and end of the simulation. The shaded areas represent the time before and after the simulation. \textit{Bottom-left:} Histogram of the mass loss as a function of the simulation time in bins of $10$~Myr. The mass loss is larger than zero at the start of the simulation because some of the stars are already unbound when the cluster is introduced in the potential. The vertical lines and shaded areas have the same meaning as in the top-left panel. \textit{Top-right:} Frequency of the simulated stream stars along the principal axis of the stream relative to the centre of the progenitor cluster $\Delta\bar{\varOmega}_1$. \textit{Bottom-right:} Angle of the simulated stream stars along the principal axis of the stream relative to the centre of the progenitor cluster $\Delta\bar{\theta}_1$.}
    \label{comparison}
\end{figure*}

Figure~\ref{comparison} shows a comparison between the GD-1 stellar stream obtained for the best-fitting configuration using PeTar (black) and the restricted \nbody\ method introduced in Section~\ref{opti_obs} (orange). The greatest differences are observed in the mass loss (bottom-left panel). For the restricted \nbody\ method, the mass loss peaks closer to the pericentres and does not present an excess of stripped stars prior to the first apocentre passage ($t\Approx -1.4$~Gyr). Furthermore, it overestimates the mass loss during the first and the last tidal shocks. These differences translate into small differences in frequency (top-right panel) and angle (bottom-right panel) along the principal axis of the stream. The greatest discrepancy is found in the inner peaks, located at $\Delta\bar{\theta}_1 \Approx 0.075$~rad. The restricted \nbody\ method produces a wider peak than PeTar. Overall, we conclude that the restricted \nbody\ method provides a reasonable approximation of the PeTar code, which is more computationally expensive.

%%%%%%%%%%%%%%%%%%%%%%%%%%%%%%%%%%%%%%%%%%%%%%%%%%%%%%%%%%%%%%%%%%%%%%%%%%%%%%

%%%%%%%%%%%%%%%%%%%%%%%%%%%%%%%%%%%%%%%%%%%%%%%%%%

% Don't change these lines
\bsp	% typesetting comment
\label{lastpage}

\end{document}